\documentclass[preprint,12pt]{elsarticle}

\usepackage{amssymb}
\usepackage{amsmath}
\usepackage{amsthm}
\usepackage{comment}
\usepackage{placeins}
\usepackage{tabularx}
\usepackage{threeparttable}
\usepackage{booktabs}

\usepackage[hidelinks]{hyperref}
\usepackage{cleveref}

\newtheorem{theorem}{Theorem}[section]
\newtheorem{lemma}[theorem]{Lemma}
\newtheorem{assumption}[theorem]{Assumption}
\newtheorem{remark}[theorem]{Remark}
\newtheorem{definition}[theorem]{Definition}

\newtheorem{corollary}[theorem]{Corollary}

\journal{Journal of Complexity}

\begin{document}

\begin{frontmatter}



\title{Zeroth-Order Langevin Quasi-Monte Carlo: Low Discrepancy Sampling with Gradient-Free Dynamics}


\author[aff1]{Haoyuan Tan} 
\author[aff1]{Zhijian He\corref{cor1}}

\cortext[cor1]{Corresponding author}
\affiliation[aff1]{organization={Department of Mathematics, South China University of Technology},
            city={Guangzhou 510641},
            country={China}}

\begin{abstract}
Sampling from an unnormalized target distribution becomes challenging when gradient information is unavailable. This paper develops a zeroth-order Langevin quasi-Monte Carlo framework that combines symmetric Gaussian random-direction gradient estimation with randomized completely uniformly distributed (CUD) sequences for the Langevin innovations. Under strong convexity and smoothness assumptions, we establish error bounds for the zeroth-order estimator, prove mean-square contractivity of the resulting recursion, and derive nonasymptotic Wasserstein and trajectory-average guarantees. For the CUD-driven estimator, contractivity is used to reduce the growing input history to a fixed-dimensional finite-window problem, allowing the low discrepancy contribution and the additional zeroth-order randomization to be controlled separately. Numerical experiments on Bayesian logistic regression and Lotka-Volterra parameter inference demonstrate the empirical benefits of CUD-driven Langevin innovations for trajectory-based integration. The results also illustrate the trade-off between finite direction gradient estimation and computational cost, including in an ordinary differential equation  setting beyond the theoretical assumptions.
\end{abstract}


\end{frontmatter}

\section{Introduction}\label{sec:Introduction}
Sampling from a probability distribution known only up to a normalizing constant is a fundamental computational problem in statistics, Bayesian inference, machine learning, and scientific computing. Let the target probability density on $\mathbb{R}^d$ be of the form
\begin{equation}\label{eq:target density}
    \pi(x)=\frac{e^{-U(x)}}{Z},\quad Z=\int_{\mathbb{R}^d}e^{-U(y)}dy,
\end{equation}
where $U:\mathbb{R}^d\rightarrow\mathbb{R}$ is a potential function and the normalizing constant $Z$ is typically unavailable. In many applications, the primary objective is not merely to generate approximate samples from $\pi$, but to estimate expectations $\pi(f)=\mathbb{E}_{X\sim \pi}[f(X)]$ for a prescribed class of test functions $f$. Langevin-based Monte Carlo methods provide an important class of algorithms for this purpose. They exploit the geometry of the target through the gradient of the potential and can be interpreted as time discretizations of a diffusion process having $\pi$ as its invariant distribution. The convergence and finite-sample behavior of Langevin Monte Carlo methods for smooth log-concave targets have consequently received substantial attention, including nonasymptotic analyses in Wasserstein and total variation metrics \cite{roberts1996exponential,dalalyan2017theoretical,durmus2017nonasymptotic,dalalyan2019user}.

For the overdamped Langevin diffusion,
\begin{equation}\label{eq:SDE}
    dX_t=-\nabla U(X_t)dt+\sqrt{2}dW_t,
\end{equation}
a standard Euler discretization leads to the unadjusted Langevin recursion
\begin{equation}\label{eq:discretization SDE}
    X_{k+1}=X_k-h\nabla U(X_k)+\sqrt{2h}\xi_{k+1},\quad \xi_{k+1}\sim \mathcal{N}(0,I_d),
\end{equation}
where $h>0$ denotes the step size. A central requirement of this construction is therefore the availability of the gradient $\nabla U$. This assumption can be restrictive when $U$ is given by a black-box simulator, when analytic differentiation is unavailable, or when gradient evaluations are substantially more expensive than function evaluations. Such situations motivate zeroth-order, or derivative-free, approximations that construct gradient surrogates solely from evaluations of $U$. Random-direction finite-difference estimators have been extensively studied in derivative-free optimization \cite{nesterov2017random,duchi2015optimal}, and related ideas have more recently been incorporated into Langevin sampling. In particular, stochastic zeroth-order discretizations of Langevin diffusions provide sampling procedures that remain applicable when direct gradient information is unavailable \cite{roy2022stochastic}.

A natural zeroth-order approximation is obtained by perturbing the current state along Gaussian directions. For $u\sim \mathcal{N}(0,I_d)$ and a smoothing radius $\nu>0$, the symmetric estimator
\begin{equation*}
    g_\nu (x,u)=\frac{U(x+\nu u)-U(x-\nu u)}{2\nu}u
\end{equation*}
requires only two function evaluations per direction and avoids the $2d$ evaluations required by coordinatewise central differences. Its expectation is naturally associated with the Gaussian-smoothed potential $U_\nu(x)=\mathbb{E}_u[U(x+\nu u)]$, so that $\mathbb{E}_u[g_\nu(x,u)]=\nabla U_\nu (x)$. Accordingly, the zeroth-order discretization introduces approximation through Gaussian smoothing and finite direction gradient estimation, in addition to the usual Euler discretization error. The analysis below quantifies these effects separately in order to make the roles of the step size $h$, smoothing radius $\nu$, and number of directions $b$ explicit.

The use of function-value information addresses the absence of gradients, but it does not address a second source of computational error: the Monte Carlo (MC) fluctuations associated with the random inputs driving the sampling algorithm. For ordinary numerical integration, quasi-Monte Carlo (QMC) methods replace independent uniform samples by point sets or sequences that cover the integration domain more evenly. Their performance is characterized through discrepancy and regularity properties of the integrand, with the classical Koksma--Hlawka principle relating deterministic integration error to star discrepancy and Hardy-Krause variation. Randomized quasi-Monte Carlo (RQMC) constructions retain suitable marginal randomization while exploiting the uniformity of low discrepancy point sets, thereby permitting unbiased estimation and variance analysis \cite{caflisch1998monte,owen1997monte,owen1997scrambled}. These ideas have proved effective far beyond elementary quadrature, and a substantial theory now exists for high-dimensional and sequential integration problems \cite{dick2013high,gerber2015sequential}.

Applying QMC ideas to a Langevin trajectory, however, is fundamentally different from applying a low discrepancy rule to a fixed-dimensional integral. A recursively generated state depends on the entire sequence of previous innovations. If $X_{k+1}=\Psi_{a_{k+1}}(X_k)$, then $X_k$ is a function of $a_1,\cdots,a_k$, and the apparent input dimension therefore grows with the trajectory length. Uniformity of the individual innovations $a_k$ alone does not capture the joint structure relevant to such a recursion. Instead, one needs suitable equidistribution of consecutive blocks $(a_k,a_{k+1},\cdots,a_{k+l-1})$ for every fixed window length $l$. This observation connects Langevin simulation with the theory of completely uniformly distributed (CUD) and weakly completely uniformly distributed sequences. Earlier work on Markov chain quasi-Monte Carlo established that carefully structured driving sequences can replace conventional independent inputs while preserving consistency under appropriate conditions, and several constructions and numerical implementations of CUD-type sequences have been investigated \cite{owen2005quasi,tribble2008construction,chen2011consistency,Ecuyer2008randomized}.

Recent work by Liu \cite{liu2023langevin} applies this principle directly to Langevin Monte Carlo and uses low discrepancy CUD sequences to generate the Gaussian innovations of the Langevin recursion. Under smoothness and convexity assumptions, this establishes a connection between Langevin sampling and low discrepancy integration along a recursively generated trajectory. The gradient-free setting considered here introduces an additional difficulty that is absent from an exact-gradient CUD-driven recursion. Even after the Langevin innovations have been replaced by a structured CUD sequence, the approximation of the drift requires new random directions at successive iterations. The resulting trajectory therefore contains two qualitatively different input mechanisms: low discrepancy dependence in the Langevin innovations and stochastic variation in the zeroth-order gradient approximation. The latter cannot in general be absorbed into the CUD discrepancy argument and requires a separate probabilistic treatment.

Low discrepancy enters the proposed method at two distinct levels. RQMC may be used within an iteration to approximate the Gaussian expectation defining $\nabla U_\nu(x)$, whereas a randomized CUD sequence is used across iterations to generate the Langevin innovations. The convergence analysis in this paper concerns the latter construction with independently randomized Gaussian directions; the RQMC direction estimator is included as an algorithmic variant for numerical comparison.

The principal analytical difficulty is that the CUD-driven trajectory is neither an independently driven Markov chain nor a fixed-dimensional QMC integral. We address this difficulty by adapting the finite-memory reduction of Liu \cite{liu2023langevin}: contractivity permits the trajectory average to be approximated by a fixed-window functional of recent CUD innovations, while the residual randomness arising from the zeroth-order directions is handled separately by probabilistic arguments.

The contributions of this paper are fourfold. First, we formulate a gradient-free Langevin QMC scheme that combines a symmetric Gaussian finite-difference drift estimator with randomized CUD innovations. Second, we establish bias, second-moment, mean-square contraction, and nonasymptotic Wasserstein bounds for the independently driven zeroth-order recursion. Third, we derive a finite-sample bound for trajectory averages using the Efron–Stein inequality. Fourth, we extend the finite-memory CUD analysis of Liu \cite{liu2023langevin} to the zeroth-order setting and obtain a trajectory error bound that isolates the additional fluctuation induced by finite direction gradient estimation.

The analysis is carried out for strongly log-concave target distributions under standard smoothness assumptions on $U$. The empirical-error results are formulated for bounded Lipschitz test functions, together with an appropriate finite-variation assumption on the deterministic finite-window functional used in the CUD quadrature argument. These conditions allow the effects of stability, zeroth-order approximation, and discrepancy to be isolated transparently. They also make clear that the window length is an analytical device rather than an algorithmic truncation parameter: the actual simulated trajectory retains its complete recursive history, while the finite-window representation is introduced only to obtain a fixed-dimensional low discrepancy problem.

The remainder of the paper is organized as follows. Section \ref{sec:Methodology} presents the zeroth-order gradient estimator and the CUD-driven Langevin construction. Section \ref{sec:Theory} establishes the theoretical results for independently driven and CUD-driven trajectories. Section \ref{sec:Experiment} reports the numerical experiments. Section \ref{sec:Conclusion} concludes with the main implications, limitations, and directions for future work. Appendix~\ref{appendix:proof of W2 distance} includes the proof for Wasserstein approximation.

\section{Methodology}\label{sec:Methodology}
Throughout this section, we work with the target density \eqref{eq:target density} and assume that $U$ can be evaluated pointwise whereas $\nabla U$ is unavailable. Our goal is to approximate expectations under $\pi$ using a Langevin recursion whose drift is estimated from function values and whose innovations may be generated by low discrepancy constructions. The following sections specify the zeroth-order gradient estimator, the randomized CUD driving sequence, and their combination in the proposed sampler.

\subsection{Langevin Dynamics and Zeroth-Order Gradient Estimation}
Recall the overdamped Langevin diffusion and its Euler discretization in \eqref{eq:SDE} and \eqref{eq:discretization SDE}. In the zeroth-order setting, the unavailable component is the drift $\nabla U(X_k)$, which is therefore  replaced by an estimator constructed solely from evaluations of $U$.

A straightforward derivative-free approximation is the coordinatewise central difference
\begin{equation}\label{eq:Gradient Approximation U_d}
    \widehat{\nabla U}(x)=\sum_{i=1}^d \frac{U(x+\nu e_i)-U(x-\nu e_i)}{2\nu}e_i,
\end{equation}
where $e_i$ is the $i$-th canonical basis vector and $\nu>0$ is the perturbation radius. Under the usual higher-order smoothness conditions, the coordinatewise central difference has a truncation error of order $O(\nu^2)$. However, \eqref{eq:Gradient Approximation U_d} requires $2d$ evaluations of $U$ per iteration, which becomes computationally expensive as the dimension increases. We therefore turn to Gaussian random-direction estimators, which are standard tools in zeroth-order optimization and have also been used in gradient-free Langevin sampling \cite{nesterov2017random,duchi2015optimal,roy2022stochastic}.

Let $u\sim \mathcal{N}(0,I_d)$ and define the two-sided zeroth-order estimator
\begin{equation*}
    g_\nu (x,u)=\frac{U(x+\nu u)-U(x-\nu u)}{2\nu}u.
\end{equation*}
Under an additional Lipschitz-Hessian condition, a centered Taylor expansion yields, for fixed $u$, $g_\nu (x,u)=uu^\top \nabla U(x)+O(\nu^2\Vert u\Vert^4)$. Without this additional higher-order smoothness, we do not rely on this local expansion; instead, the exact Gaussian-smoothing identity below provides the basis for the subsequent analysis. Since a standard Gaussian vector satisfies $\mathbb{E}_u[uu^\top]=I_d$, averaging over $u$ recovers the gradient up to the smoothing effect induced by $\nu$.

To state this relation exactly, define the Gaussian-smoothed potential
\begin{equation}\label{eq:Gaussian smoothed potential}
    U_\nu(x)=\mathbb{E}_u[U(x+\nu u)],\quad u\sim \mathcal{N}(0,I_d).
\end{equation}
By symmetry of the Gaussian distribution,
\begin{align*}
    \mathbb{E}_u[g_\nu(x,u)]&=\frac{1}{2\nu}(\mathbb{E}_u[U(x+\nu u)u]-\mathbb{E}_u[U(x-\nu u)u])\\
    &=\frac{1}{\nu}\mathbb{E}_u[U(x+\nu u)u].
\end{align*}
The Gaussian Stein identity further gives $\nabla U_\nu(x)=\frac{1}{\nu}\mathbb{E}_u[U(x+\nu u)u]$, and therefore
\begin{equation}\label{eq:E_u g_nu}
    \mathbb{E}_u[g_\nu(x,u)]=\nabla U_\nu(x).
\end{equation}
Thus, $g_\nu(x,u)$ is an unbiased estimator of the gradient of the smoothed potential $U_\nu$, rather than of $\nabla U$ itself. 
Identity \eqref{eq:E_u g_nu} is the standard Gaussian-smoothing/Stein representation underlying Gaussian zeroth-order gradient estimation; see, for example, \cite{nesterov2017random,roy2022stochastic}. The estimator used here differs from the one-sided estimator analyzed in \cite{roy2022stochastic} in that it uses the symmetric evaluations $U(x+\nu u)$ and $U(x-\nu u)$. This centered construction remains unbiased for the gradient of the smoothed potential $U_\nu$, but leads to different bias and moment bounds.

Suppose that $b$ Gaussian directions are used at iteration $k$. Denote the randomization by $R_k=(u_{k,1},\cdots,u_{k,b})$. The corresponding Monte Carlo estimator is
\begin{equation}\label{eq:MC g_nu_b}
    \widehat{g}_{\nu,b}(x;R_k)=\frac{1}{b}\sum_{j=1}^b\frac{U(x+\nu u_{k,j})-U(x-\nu u_{k,j})}{2\nu}u_{k,j},\ u_{k,j}\overset{i.i.d.}{\sim} \mathcal{N}(0,I_d).
\end{equation}
By \eqref{eq:E_u g_nu}, $\mathbb{E}_{R_k}\left[\widehat{g}_{\nu,b}(x;R_k)\right]=\nabla U_\nu(x)$. Substituting \eqref{eq:MC g_nu_b} into the Langevin recursion gives the zeroth-order Monte Carlo update
\begin{equation}\label{eq:MC discretization SDE}
    X_{k+1}=X_k-h\widehat{g}_{\nu,b}(X_k;R_{k+1})+\sqrt{2h}\xi_{k+1},\quad \xi_{k+1}\overset{i.i.d.}{\sim} \mathcal{N}(0,I_d).
\end{equation}
Since the mean drift in \eqref{eq:MC discretization SDE} is $-\nabla U_\nu$, the corresponding smoothed Langevin diffusion is
\begin{equation*}
    dX_t=-\nabla U_\nu(X_t)dt+\sqrt{2}dW_t
\end{equation*}
with target density $\pi_\nu(x)\propto e^{-U_\nu(x)}$.

Equation \eqref{eq:MC discretization SDE} makes explicit that the finite direction estimator targets the smoothed drift $\nabla U_\nu$ rather than $\nabla U$ itself. The quantitative consequences of this distinction are analyzed in Section \ref{sec:Theory}.

\subsection{CUD Sequences}\label{subsec:CUD sequences}
The low discrepancy structure used to drive the Langevin trajectory is based on completely uniformly distributed (CUD) sequences. Because $X_k$ depends recursively on the preceding innovations, marginal uniformity of individual driving vectors is not sufficient; the relevant requirement is joint equidistribution of consecutive input blocks. CUD sequences provide precisely this form of temporal uniformity. The concept originates from Korobov \cite{korobov1948functions} and has subsequently been developed for Markov chain quasi-Monte Carlo methods \cite{owen2005quasi,tribble2008construction,chen2011consistency,Ecuyer2008randomized}. Following the Langevin QMC construction of Liu \cite{liu2023langevin}, we use randomized CUD inputs to generate successive Langevin innovations, while extending the resulting recursion to accommodate zeroth-order drift estimation.

For a point set $P_N=\{x_1,\cdots,x_N\}\subset [0,1]^q$, with repeated points counted according to their multiplicities, the star discrepancy is defined by
\begin{equation*}
    D_N^*(P_N)=\sup_{z\in[0,1]^q}\left\vert \frac{1}{N}\sum_{i=1}^N\mathbf{1}_{[0,z)}(x_i)-\prod_{j=1}^q z_j\right\vert,
\end{equation*}
where $\mathbf{1}_{[0,z)}(\cdot)$ is the indicator function of the axis-aligned box $[0,z)$.

\begin{definition}
    A sequence $\{v_i\}_{i\geq 0}\subset [0,1]$ is  CUD if, for every positive integer $q$, the overlapping $q$-dimensional blocks $(v_i,v_{i+1},\cdots,v_{i+q-1}),\ i\geq 0$, are uniformly distributed in $[0,1]^q$ in the sense that
    \begin{equation*}
        D_{N-q+1}^*\left(\left\{(v_i,\cdots,v_{i+q-1})\right\}_{i=0}^{N-q}\right)\rightarrow 0\quad \text{as } N\rightarrow\infty.
    \end{equation*}
    Let $v^{(r)}=\left(v_0^{(r)},\cdots,v_{N_r-1}^{(r)} \right)\in [0,1]^{N_r},\ r\geq 1$, be a family of finite scalar sequences with $N_r\rightarrow\infty$ as $r\rightarrow\infty$. This array is called array-CUD if, for every fixed positive integer $q$,
    \begin{equation*}
        D_{N_r-q+1}^*\left(\left\{\left(v_i^{(r)},\cdots,v_{i+q-1}^{(r)}\right) \right\}_{i=0}^{N_r-q}\right)\rightarrow 0\quad \text{as } r\rightarrow\infty.
    \end{equation*}
    Here $v^{(r)}$ denotes the $(r)$-th row of the array, and $N_r$ is its length.
\end{definition}

A CUD sequence is generally a deterministic object, and the CUD property alone should not be interpreted as a statement about the marginal distribution of an individual point. For the probabilistic analysis below, we use a randomized CUD construction. Following the randomization used in Langevin QMC \cite{liu2023langevin}, one convenient choice is the Cranley–Patterson random shift \cite{cranley1976randomization}. Let $\widetilde{a}_k\in (0,1)^d$ denote the $d$-dimensional vectors obtained from the underlying array-CUD construction, let $\Delta_\mathrm{shift}\sim \text{Unif}((0,1)^d)$, and define 
\begin{equation}\label{eq:a_k}
    a_k=(\widetilde{a}_k+\Delta_\mathrm{shift})\ \text{mod }1.
\end{equation}
The same shift is applied to all driving vectors within one randomized replication, while independent shifts may be used for independent replications. Each $a_k$ is then marginally uniform on $(0,1)^d$, although the sequence remains dependent across $k$. Let $\Phi$ denote the cumulative distribution function of the standard normal distribution, and let $\Phi^{-1}$ denote its inverse. Consequently, $\Phi^{-1}(a_k)\sim \mathcal{N}(0,I_d)$ marginally. This marginal-uniform property will be used in the moment calculations below, whereas the CUD property controls the joint low discrepancy structure of consecutive driving blocks.

The relevance of CUD sequences to Langevin sampling follows directly from the recursive structure of the algorithm. If a sequence of uniform vectors $a_k\in[0,1]^d$ is transformed into Gaussian innovations, the exact-gradient Langevin update can be written as
\begin{equation*}
    X_{k+1}=X_k-h\nabla U(X_k)+\sqrt{2h}\Phi^{-1}(a_{k+1}).
\end{equation*}
Although only $a_{k+1}$ enters explicitly at iteration $k+1$, the state $X_k$ depends recursively on $a_k,a_{k-1},a_{k-2},\cdots$. Consequently, pointwise uniformity of $a_k\in[0,1]^d$ does not by itself characterize the inputs relevant to the trajectory. For a fixed window length $l$, one instead requires the consecutive block $(a_k,a_{k+1},\cdots,a_{k+l-1})$ to cover $[0,1]^{ld}$ uniformly. This is precisely the type of temporal equidistribution imposed by the CUD property. For finite simulations, we use the LFSR-based array-CUD construction adopted in Liu \cite{liu2023langevin}. The relevant period and discrepancy properties of such shift-register constructions are classical; in particular, the discrepancy bound used in the theoretical discussion below is related to results of Niederreiter \cite{niederreiter1992random}. The block-discrepancy estimate used in the convergence analysis is stated in Lemma \ref{lemma:star discrepancy}.

\subsection{CUD-driven Zeroth-order Langevin algorithms}
Let $a_1,a_2,\cdots\in(0,1)^d$ denote a randomized CUD sequence constructed as described in Section \ref{subsec:CUD sequences}. Thus each $a_k$ is marginally uniform on $(0,1)^d$, while consecutive vectors retain the dependence and low discrepancy structure inherited from the underlying CUD construction. The Langevin innovation at iteration $k+1$ is generated as $\xi_{k+1}=\Phi^{-1}(a_{k+1})$, so that $\xi_{k+1}\sim\mathcal{N}(0,I_d)$ marginally. Combining the CUD innovation with the zeroth-order gradient estimator yields
\begin{equation*}
    X_{k+1}=X_k-h\widehat{g}_{\nu,b}(X_k;R_{k+1})+\sqrt{2h}\Phi^{-1}(a_{k+1}),
\end{equation*}
where $\widehat{g}_{\nu,b}$ denotes the MC zeroth-order estimator defined in \eqref{eq:MC g_nu_b}.

Define the one-step map
\begin{equation}\label{eq:Psi_a_R}
    \Psi_{a,R}(x)=x-h\widehat{g}_{\nu,b}(x;R)+\sqrt{2h}\Phi^{-1}(a).
\end{equation}
The simulated trajectory can then be written  as $X_{k+1}=\Psi_{a_{k+1},R_{k+1}}(X_k)$. This one-step formulation will be used in the theoretical analysis to describe stability and finite-window compositions of the Langevin dynamics.

\section{Theoretical Analysis of Zeroth-Order Langevin Dynamics}\label{sec:Theory}
This section develops the theoretical foundations of the zeroth-order Langevin scheme introduced in Section \ref{sec:Methodology}. We first quantify the approximation error induced by Gaussian smoothing and the stochastic error associated with the Gaussian random-direction estimator. We then establish a mean-square stability property of the corresponding one-step map and derive a nonasymptotic Wasserstein bound for the zeroth-order Langevin discretization.

Throughout this section, $\Vert\cdot\Vert$ denotes the Euclidean norm on $\mathbb{R}^d$, while $\Vert\cdot\Vert_{\mathrm{op}}$ denotes the induced operator norm for matrices.

\subsection{Assumptions and  Zeroth-Order Bounds}
We begin with the regularity conditions imposed on the target potential.
\begin{assumption}\label{assumption:potential function}
    The potential $U\in C^2(\mathbb{R}^d)$ is $m$-strongly convex and has an $M$-Lipschitz continuous gradient. That is, for all $x,y\in\mathbb{R}^d$,
    \begin{equation*}
        U(x)\geq U(y)+\nabla U(y)^\top (x-y)+\frac{m}{2}\Vert x-y\Vert^2,\ \Vert \nabla U(x)-\nabla U(y)\Vert\leq M\Vert x-y\Vert.
    \end{equation*}
    Equivalently, at every point where the Hessian is evaluated, $$mI_d\preceq \nabla^2U(x)\preceq MI_d,$$ where $A\preceq B$ means that $B-A$ is positive semidefinite for symmetric matrices $A$ and $B$. The strong-convexity condition is equivalent to the strong monotonicity property
    \begin{equation*}
        \langle\nabla U(x)-\nabla U(y),x-y\rangle\geq m\Vert x-y\Vert^2.
    \end{equation*}
\end{assumption}
Gaussian smoothing preserves the $m$-strong convexity and $M$-smoothness of $U$ under Assumption \ref{assumption:potential function} because both properties are stable under averaging. To quantify the resulting perturbation of the drift, define
\begin{equation*}
    \beta_\nu:=\sup_{x\in\mathbb{R}^d} \Vert\nabla U_\nu(x)-\nabla U(x)\Vert.
\end{equation*}
The following two lemmas bound the smoothing bias and the second moment of the symmetric two-sided estimator. Related Gaussian-smoothing estimates are standard in zeroth-order optimization and sampling \cite{nesterov2017random,roy2022stochastic}, but the centered estimator considered here yields different constants from the one-sided construction in \cite{roy2022stochastic}.

\begin{lemma}\label{lemma:zo gradient bias}
    Under Assumption \ref{assumption:potential function},
    \begin{equation*}
        \beta_\nu\leq M\nu\sqrt{d}.
    \end{equation*}
    If, in addition, $\nabla^2 U$ is $K$-Lipschitz, i.e.,
    \begin{equation*}
        \Vert\nabla^2 U(x)-\nabla^2 U(y)\Vert_\mathrm{op}\leq K\Vert x-y\Vert,
    \end{equation*}
    then a sharper bound $\beta_\nu\leq \frac{K}{2}\nu^2 d$ holds.
\end{lemma}
\begin{proof}
    By definition \eqref{eq:Gaussian smoothed potential}, 
    \begin{equation*}
        \Vert \nabla U_\nu(x)-\nabla U(x)\Vert\leq\mathbb{E}\Vert \nabla U(x+\nu u)-\nabla U(x)\Vert\leq M\nu\mathbb{E}\Vert u\Vert\leq M\nu\sqrt{d}.
    \end{equation*}

    Under the additional assumption that the Hessian is $K$-Lipschitz, a Taylor expansion of the gradient gives
    \begin{equation*}
        \nabla U(x+\nu u)=\nabla U(x)+\nu \nabla^2 U(x)u+\mathcal{R}(x,\nu u),\ \Vert\mathcal{R}(x,\nu u)\Vert\leq \frac{K}{2}\nu^2\Vert u\Vert^2.
    \end{equation*}
    Taking expectations and using $\mathbb{E}u=0$, we obtain $\nabla U_\nu(x)-\nabla U(x)=\mathbb{E}\mathcal{R}(x,\nu u)$. It follows that
    \begin{equation*}
        \Vert\nabla U_\nu(x)-\nabla U(x)\Vert\leq \Vert\mathbb{E}\mathcal{R}(x,\nu u)\Vert\leq \mathbb{E}\Vert\mathcal{R}(x,\nu u)\Vert\leq \frac{K}{2}\nu^2\mathbb{E}\Vert u\Vert^2=\frac{K}{2}\nu^2 d.
    \end{equation*}
\end{proof}

The next result controls the second moment of the two-sided random-direction estimator $g_\nu(x,u)$.
\begin{lemma}\label{lemma:g_nu second moment}
    Under Assumption \ref{assumption:potential function}, 
    \begin{equation}\label{eq:g_nu second moment}
        \mathbb{E}_u\Vert g_\nu(x,u)\Vert^2\leq 2(d+2)\Vert\nabla U(x)\Vert^2+\frac{M^2\nu^2}{2}d(d+2)(d+4).
    \end{equation}
    Consequently, if $R=(u_1,\cdots,u_b),\ u_1,\cdots,u_b\overset{i.i.d.}{\sim}\mathcal{N}(0,I_d)$, then
    \begin{equation}\label{eq:MC zo gradient variance}
        \mathbb{E}_R\left\Vert \widehat{g}_{\nu,b}(x;R)-\nabla U_\nu(x)\right\Vert^2\leq \frac{2(d+2)}{b}\Vert\nabla U(x)\Vert^2+\frac{M^2\nu^2}{2b}d(d+2)(d+4).
    \end{equation}
\end{lemma}
\begin{proof}
    By the fundamental theorem of calculus,
    \begin{align*}
        \frac{U(x+\nu u)-U(x-\nu u)}{2\nu}&=\frac{1}{2}\int_{-1}^1\langle\nabla U(x+t\nu u),u\rangle dt\\
        &=\frac{1}{2}\int_{-1}^1\langle\nabla U(x),u\rangle dt+\frac{1}{2}\int_{-1}^1\langle\nabla U(x+t\nu u)-\nabla U(x),u\rangle dt\\
        :&=\langle\nabla U(x),u\rangle +r(x,u).
    \end{align*}
    Using the Cauchy–Schwarz inequality and the $M$-Lipschitz continuity of the gradient,
    \begin{align*}
        \vert r(x,u)\vert&=\left\vert\frac{1}{2}\int_{-1}^1\langle\nabla U(x+t\nu u)-\nabla U(x),u\rangle dt\right\vert\\
        &\leq \frac{1}{2}\int_{-1}^1\Vert\nabla U(x+t\nu u)-\nabla U(x)\Vert\Vert u\Vert dt\\
        &\leq \frac{1}{2}\int_{-1}^1 M\vert t\vert\nu \Vert u\Vert\cdot \Vert u\Vert dt\\
        &=\frac{M\nu}{2}\Vert u\Vert^2.
    \end{align*}
    Hence,
    \begin{align*}
        \Vert g_\nu(x,u)\Vert^2&=\Vert \langle\nabla U(x),u\rangle u+r(x,u)u\Vert^2\\
        &\leq 2\Vert\langle\nabla U(x),u\rangle u \Vert^2+2\Vert r(x,u)u \Vert^2\\
        &\leq 2\langle\nabla U(x),u\rangle^2\Vert u\Vert^2+\frac{M^2\nu^2}{2}\Vert u\Vert^6.
    \end{align*}
    For a standard Gaussian vector $u$,
    \begin{equation*}
        \mathbb{E}\left[\langle\nabla U(x),u\rangle^2\Vert u\Vert^2\right]=(d+2)\Vert\nabla U(x)\Vert^2,\ \mathbb{E}\Vert u\Vert^6=d(d+2)(d+4).
    \end{equation*}
    Therefore, this proves \eqref{eq:g_nu second moment}.

    For the averaged estimator \eqref{eq:MC g_nu_b}, since $u_j$'s are independent and \eqref{eq:E_u g_nu} holds, we obtain
    \begin{align*}
        \mathbb{E}_R\left\Vert \widehat{g}_{\nu,b}(x;R)-\nabla U_\nu(x)\right\Vert^2&=\frac{1}{b}\mathbb{E}\left\Vert g_\nu(x,u)-\nabla U_\nu(x)\right\Vert^2\\
        &=\frac{1}{b}\left(\mathbb{E}\left\Vert g_\nu(x,u)\right\Vert^2-\left\Vert\nabla U_\nu(x)\right\Vert^2\right)\\
        &\leq \frac{1}{b} \mathbb{E}\left\Vert g_\nu(x,u)\right\Vert^2.
    \end{align*}
    This proves \eqref{eq:MC zo gradient variance}.
\end{proof}

Lemma \ref{lemma:zo gradient bias} and Lemma \ref{lemma:g_nu second moment} quantify the approximation errors introduced by Gaussian smoothing and finite direction gradient estimation. These bounds will be combined with standard synchronous-coupling estimates for the stationary Langevin diffusion in the Wasserstein approximation analysis below.

\subsection{Stability and Wasserstein Approximation}\label{subsec:Stability and Wasserstein Approximation}
We next study the stability of the zeroth-order Langevin recursion. In this subsection, we denote $\Psi_{a,R}$ as a one-step map \eqref{eq:Psi_a_R} using the MC point set in the zeroth-order method.

The first result establishes that two states subjected to the same Langevin innovation and the same collection of zeroth-order directions become closer in mean square. Denote
\begin{equation*}
    K_b^2:=M^2\left(1+\frac{d(d+2)}{b}\right),\quad q_b^2:=1-2mh+h^2K_b^2>0.
\end{equation*}

\begin{lemma}\label{lemma:E Psi_a_R MC upper bound}
    Under Assumption \ref{assumption:potential function}, suppose that $0<h<2m/K_b^2$. Then $q_b\in(0,1)$, and for every $a\in(0,1)^d$ and all $x,y\in\mathbb{R}^d$
    \begin{equation}\label{eq:E Psi_a_R MC upper bound}
        \mathbb{E}_R\left\Vert\Psi_{a,R}(x)-\Psi_{a,R}(y)\right\Vert^2\leq q_b^2\Vert x-y\Vert^2.
    \end{equation}
\end{lemma}
\begin{proof}
    Let $\Delta=x-y$. For a single Gaussian direction $u$, the fundamental theorem of calculus gives
    \begin{align*}
        U(x+\nu u)-U(y+\nu u)&=\int_0^1\langle\nabla U(y+t\Delta+\nu u),\Delta\rangle dt\\
        U(x-\nu u)-U(y-\nu u)&=\int_0^1\langle\nabla U(y+t\Delta-\nu u),\Delta\rangle dt.
    \end{align*}
    Subtracting the two identities, denote
    \begin{align*}
        A:&=U(x+\nu u)-U(y+\nu u)-[U(x-\nu u)-U(y-\nu u)]\\
        &=\int_0^1\langle\nabla U(y+t\Delta+\nu u)-\nabla U(y+t\Delta-\nu u),\Delta\rangle dt.
    \end{align*}
    By the Cauchy-Schwarz inequality and the $M$-Lipschitz continuity of $\nabla U$,
    \begin{align*}
        \vert A\vert&\leq \int_0^1\Vert\nabla U(y+t\Delta+\nu u)-\nabla U(y+t\Delta-\nu u)\Vert\Vert\Delta\Vert dt\\
        &\leq \int_0^12M\nu\Vert u\Vert\Vert\Delta\Vert dt\\
        &=2M\nu\Vert u\Vert\Vert\Delta\Vert.
    \end{align*}
    Consequently,
    \begin{equation*}
        \Vert g_\nu(x,u)-g_\nu(y,u)\Vert=\left\vert\frac{A}{2\nu}\right\vert\Vert u\Vert\leq M\Vert\Delta\Vert\Vert u\Vert^2.
    \end{equation*}
    For $j=1,\cdots,b$, denote $\eta_j:=g_\nu(x,u_j)-g_\nu(y,u_j)$. Then $\mathbb{E}[\eta_j]=\nabla U_\nu(x)-\nabla U_\nu(y)$, and
    \begin{equation*}
        \widehat{g}_{\nu,b}(x;R)-\widehat{g}_{\nu,b}(y;R)=\frac{1}{b}\sum_{j=1}^b\eta_j.
    \end{equation*}
    From the independence of $\eta_j$,
    \begin{align*}
        \mathbb{E}_R\left\Vert\widehat{g}_{\nu,b}(x;R)-\widehat{g}_{\nu,b}(y;R) \right\Vert^2&=\Vert\mathbb{E}[\eta_j] \Vert^2+\mathbb{E}_R\left\Vert\frac{1}{b}\sum_{j=1}^b(\eta_j-\mathbb{E}[\eta_j]) \right\Vert^2\\
        &\leq \Vert\nabla U_\nu(x)-\nabla U_\nu(y) \Vert^2+\frac{1}{b}\mathbb{E}\Vert g_\nu(x,u)-g_\nu(y,u) \Vert^2\\
        &\leq K_b^2\Vert\Delta\Vert^2.
    \end{align*}
    Under synchronous coupling, the Langevin innovation in $\Psi_{a,R}$ is identical for the two trajectories and therefore cancels. Hence
    \begin{align*}
        \mathbb{E}_R\left\Vert\Psi_{a,R}(x)-\Psi_{a,R}(y)\right\Vert^2=&\Vert\Delta\Vert^2-2h\langle\Delta,\nabla U_\nu(x)-\nabla U_\nu(y)\rangle\\
        &+h^2\mathbb{E}_R\left\Vert\widehat{g}_{\nu,b}(x;R)-\widehat{g}_{\nu,b}(y;R) \right\Vert^2\\
        \leq&q_b^2\Vert\Delta\Vert^2.
    \end{align*}
\end{proof}
\begin{remark}
    Lemma \ref{lemma:E Psi_a_R MC upper bound} shows that the stochastic zeroth-order recursion retains a contraction mechanism despite the random approximation of the drift. Importantly, this contraction is obtained by coupling two trajectories with the same random directions. The zeroth-order randomness therefore affects the contraction coefficient through $K_b$, but does not destroy stability when the step size is sufficiently small.
\end{remark}

We now introduce an auxiliary transition kernel associated with independently randomized one-step updates. For $x\in\mathbb{R}^d$ and a measurable set $B\subset\mathbb{R}^d$, define
\begin{equation*}
    P_{h,\nu,b}(x,B)=\mathbb{P}(\Psi_{A,R}(x)\in B),
\end{equation*}
where $A\sim \mathrm{Unif}((0,1)^d)$ and $A$ is independent of $R$. Since $\Phi^{-1}(A)\sim \mathcal{N}(0,I_d)$, the kernel $P_{h,\nu,b}$ is the transition kernel of the zeroth-order Langevin recursion when both the Langevin innovation and the random directions are independently regenerated at every iteration. For a probability measure $\mu$, define
\begin{equation*}
    (\mu P_{h,\nu,b})(B):=\int_{\mathbb{R}^d}P_{h,\nu,b}(x,B)\mu(dx),
\end{equation*}
and for an integrable function $f$,
\begin{equation*}
    \mu P_{h,\nu,b}(f):=\int f(y)(\mu P_{h,\nu,b})(dy).
\end{equation*}
The $k$-fold composition of the kernel is denoted by $P_{h,\nu,b}^k$.

The distributional approximation will be measured in the quadratic Wasserstein distance
\begin{equation*}
    W_2(\mu, \eta) = \inf_{\gamma \in \Gamma(\mu, \eta)} \left( \int_{\mathbb{R}^d \times \mathbb{R}^d} \Vert x - y\Vert ^2 \gamma(dx, dy) \right)^{1/2},
\end{equation*}
where $\Gamma(\mu, \eta)$ denotes the collection of all couplings of $\mu$ and $\eta$.

We now quantify the accumulated discrepancy between the zeroth-order discretization and the target distribution. Define
\begin{equation}\label{eq:V_b^2}
    V_b^2=4\frac{d+2}{b}Md+\frac{M^2\nu^2}{2b}d(d+2)(d+4).
\end{equation}

\begin{theorem}\label{theorem:W2 distance}
    Suppose that Assumption \ref{assumption:potential function} holds and the step size satisfies $0<h\leq \frac{2}{M+m}$ and $h\left(4\frac{d+2}{b}M^2+\frac{3}{4}m^2 \right)\leq m$. If the initial distribution is $X_0\sim \pi$, then for every $k\geq 1$,
    \begin{equation}\label{eq:B_h_nu_b}
        W_2(\pi P_{h,\nu,b}^k,\pi)\leq B_{h,\nu,b}:=\frac{3.3M}{m}\sqrt{hd}+\frac{2\beta_\nu}{m}+\sqrt{\frac{2h}{m}}V_b.
    \end{equation}
\end{theorem}
We adapt the synchronous-coupling argument of Roy et al. \cite{roy2022stochastic} to the symmetric estimator in \eqref{eq:MC g_nu_b}, using Lemmas \ref{lemma:zo gradient bias} and \ref{lemma:g_nu second moment} to control the corresponding smoothing bias and stochastic gradient error. For completeness, we provide the proof of Theorem \ref{theorem:W2 distance} in  Appendix \ref{appendix:proof of W2 distance}.

\begin{remark}
    The bound in \eqref{eq:B_h_nu_b} separates the three approximation mechanisms introduced in Section \ref{sec:Methodology}:
    \begin{equation*}
        B_{h,\nu,b} = \underbrace{\frac{3.3M}{m} \sqrt{hd}}_{\text{time discretization}} + \underbrace{\frac{2\beta_{\nu}}{m}}_{\text{Gaussian smoothing}} + \underbrace{\sqrt{\frac{2h}{m}} V_b}_{\text{stochastic zeroth-order estimation}} .
    \end{equation*}
    The first term is the discretization error associated with replacing the continuous-time Langevin diffusion by an Euler recursion. It vanishes at order $O(\sqrt{h})$. The second term is the deterministic bias caused by replacing $U$ with its Gaussian smoothing $U_\nu$. By Lemma \ref{lemma:zo gradient bias}, $\frac{2\beta_{\nu}}{m}\leq \frac{2M}{m}\nu\sqrt{d}$. The final term represents the error introduced by the stochastic approximation of $\nabla U_\nu$. From \eqref{eq:V_b^2}, for fixed $d$ and $\nu$, 
    \begin{equation*}
        \sqrt{\frac{2h}{m}} V_b=O\left(\sqrt{\frac{h}{b}}\right).
    \end{equation*}
    Thus, increasing the number of random directions $b$ reduces the stochastic zeroth-order error, whereas reducing the smoothing radius $\nu$ controls the discrepancy between the smoothed and original target potentials. These effects arise from distinct approximation mechanisms and should therefore be considered separately when selecting numerical parameters. Moreover, Theorem \ref{theorem:W2 distance} shows that the use of zeroth-order information does not alter the basic stability mechanism of Langevin dynamics under strong convexity and smoothness. For sufficiently small $h$, the accumulation of local discretization and gradient-estimation errors is controlled by the contractive drift, leading to a uniform-in-$k$ Wasserstein approximation bound for the independently driven recursion initialized from $\pi$. In practice, decreasing $h$ improves the discretization accuracy at the cost of more iterations, while decreasing $\nu$ reduces the smoothing bias but may increase the sensitivity of the finite-difference estimator. Similarly, increasing $b$ reduces the stochastic estimation error but requires additional function evaluations.
\end{remark}

\subsection{Finite-Sample Analysis of the Independently Driven Zeroth-Order Estimator}
Theorem \ref{theorem:W2 distance} controls the marginal law of an individual iterate. We now study the empirical estimator generated by the full trajectory,
\begin{equation}\label{eq:widehat_pi_n(f)}
    \widehat{\pi}_n(f)=\frac{1}{n}\sum_{k=1}^n f(X_k).
\end{equation}
Unlike a marginal Wasserstein bound, the analysis of $\widehat{\pi}_n(f)$ must account for the dependence propagated through the recursion. We first establish a uniform second-moment bound that applies both to independently driven innovations and to randomized CUD innovations with uniform marginals, and then derive the finite-sample bound for the independently driven chain.
\begin{assumption}\label{assumption:test function}
    The test function $f:\mathbb{R}^d\rightarrow \mathbb{R}$ is bounded and $L_f$-Lipschitz. That is, 
    \begin{equation*}
        \vert f(x)-f(y)\vert\leq L_f\Vert x-y\Vert,\ \Vert f\Vert_\infty:=\sup_{x\in\mathbb{R}^d}\vert f(x)\vert <\infty.
    \end{equation*}
\end{assumption}

The following result provides the uniform moment control required in the finite-sample analysis.
\begin{lemma}\label{lemma:X_k second moment}
    Suppose that Assumption \ref{assumption:potential function} holds, $\mathbb{E}\Vert X_0\Vert^2<\infty$, and the step size satisfies the condition of Lemma \ref{lemma:E Psi_a_R MC upper bound}. Then
    \begin{equation*}
        \sup_{k\geq 0}\mathbb{E}\Vert X_k\Vert^2<\infty,\ \int_{\mathbb{R}^d} \Vert x\Vert^2\pi(dx)<\infty.
    \end{equation*}
    Here $X_k=\Psi_{a_k,R_k}(X_k)$, where $a_k$ are either i.i.d. uniform inputs on $(0,1)^d$ or randomized CUD inputs with uniform marginals.
    Moreover, if $Y\sim \pi$ is independent of the trajectory, then there exists a finite constant $C_X$, such that
    \begin{equation*}
        \sup_{k\geq 0}\left(\mathbb{E}\Vert X_k-Y\Vert^2\right)^{1/2}\leq C_X.
    \end{equation*}
\end{lemma}
\begin{proof}
    Let $x_*=\arg\min_x U(x)$. By strong convexity
    \begin{equation*}
        U(x)\geq U(x_*)+\frac{m}{2}\Vert x-x_*\Vert^2.
    \end{equation*}
    Hence $e^{-U(x)}$ is dominated by a Gaussian tail, which implies $\int_{\mathbb{R}^d} \Vert x\Vert^2\pi(dx)<\infty$. A more explicit centered bound follows from integration by parts. Since $\nabla U(x)e^{-U(x)}=-\nabla e^{-U(x)}$ and the divergence theorem, we have
    \begin{align*}
        \mathbb{E}_\pi[\langle\nabla U(X),X-x_*\rangle]&=-\frac{1}{Z}\int \left\langle\nabla e^{-U(x)},x-x_*\right\rangle dx\\
        &=\frac{1}{Z}\int e^{-U(x)}\cdot \mathrm{div}(x-x_*) dx\\
        &=\frac{1}{Z}\int e^{-U(x)}\cdot d\ dx=d.
    \end{align*}
    On the other hand, $\nabla U(x_*)=0$, and strong monotonicity gives
    \begin{equation*}
        \langle\nabla U(x),x-x_*\rangle\geq m\Vert x-x_*\Vert^2.
    \end{equation*}
    Therefore, $m\mathbb{E}_\pi\Vert X-x_*\Vert^2\leq \mathbb{E}_\pi[\langle\nabla U(X),X-x_*\rangle]\leq d$. Hence,
    \begin{equation*}
        \int \Vert x\Vert^2\pi(dx)=\mathbb{E}_\pi\Vert X\Vert^2\leq 2\mathbb{E}_\pi\Vert X-x_*\Vert^2+2\mathbb{E}_\pi\Vert x_*\Vert^2\leq \frac{2d}{m}+2\Vert x_*\Vert^2.
    \end{equation*}

    We next establish the corresponding uniform bound for the simulated trajectory. Set $r_k:=\left(\mathbb{E}\Vert X_k-x_*\Vert^2\right)^{1/2}$. By the $L^2$ Minkowski inequality $r_{k+1}\leq A_k+B_k$, where
    \begin{align*}
        A_k&=\left(\mathbb{E}\Vert\Psi_{a_{k+1},R_{k+1}}(X_k)-\Psi_{a_{k+1},R_{k+1}}(x_*) \Vert^2 \right)^{1/2}\\
        B_k&=\left(\mathbb{E}\Vert\Psi_{a_{k+1},R_{k+1}}(x_*)-x_* \Vert^2 \right)^{1/2}.
    \end{align*}
    Lemma \ref{lemma:E Psi_a_R MC upper bound} implies $A_k\leq q_b r_k$. At $x_*$, 
    \begin{equation*}
        \Psi_{a,R}(x_*)-x_*=-h \widehat{g}_{\nu,b}(x_*;R)+\sqrt{2h}\Phi^{-1}(a).
    \end{equation*}
    Since every randomized CUD point $a_k$ has a uniform marginal distribution on $(0,1)^d$, $\mathbb{E}\Vert\Phi^{-1}(a_k)\Vert^2=d$. Furthermore, $\nabla U(x_*)=0$ and Lemma \ref{lemma:g_nu second moment} yields
    \begin{equation*}
        \mathbb{E}\Vert g_\nu(x_*,u)\Vert^2\leq \frac{M^2\nu^2}{2}d(d+2)(d+4).
    \end{equation*}
    Consequently
    \begin{align*}
        B_k^2&\leq \mathbb{E}\Vert h \widehat{g}_{\nu,b}(x_*;R)\Vert^2 +\mathbb{E}\Vert \sqrt{2h}\Phi^{-1}(a)\Vert^2 \\
        &\leq h^2\frac{1}{b}\sum_{j=1}^b\mathbb{E}\Vert g_\nu(x_*,u_j)\Vert^2+2hd\\
        &\leq \frac{h^2M^2\nu^2}{2}d(d+2)(d+4)+2hd\\
        :&=C_*^2.
    \end{align*}
    Thus, $r_{k+1}\leq q_b r_k+B_k\leq q_b r_k+C_*$, and iteration gives
    \begin{equation*}
        r_k\leq q_b^k r_0+C_*\sum_{j=0}^{k-1}q_b^j\leq r_0+\frac{C_*}{1-q_b}.
    \end{equation*}
    Because $q_b<1$, the right-hand side is independent of $k$, proving $\sup_{k\geq 0}\mathbb{E}\Vert X_k\Vert^2<\infty$. Using Minkowski's inequality for an independent $Y\sim\pi$, gives
     \begin{equation*}
        \sup_{k\geq 0}\left(\mathbb{E}\Vert X_k-Y\Vert^2\right)^{1/2}\leq r_0+\frac{C_*}{1-q_b}+\sqrt{\frac{d}{m}} =:C_X.
    \end{equation*}
\end{proof}

The moment bound also guarantees that the second moment of the zeroth-order estimator remains uniformly controlled along all finite-window trajectories considered below. We therefore let $C_g<\infty$ denote a constant satisfying
\begin{equation}\label{eq:C_g}
    2(d+2)\mathbb{E}\Vert \nabla U(Y)\Vert^2+\frac{M^2\nu^2}{2}d(d+2)(d+4)\leq C_g
\end{equation}
uniformly over both the trajectory states $X_k$, and the auxiliary states $Y$ appearing in the finite-window couplings considered below. Here $Y$ in \eqref{eq:C_g} denotes a generic state from either group and is distinct from the independent $\pi$-distributed variable introduced above. Such a constant exists by Lemma \ref{lemma:X_k second moment} and the $M$-Lipschitz continuity of $\nabla U$. In particular, Lemma \ref{lemma:g_nu second moment} implies
\begin{equation*}
    \mathbb{E}\left\Vert \widehat{g}_{\nu,b}(Y; R) - \nabla U_\nu(Y)\right\Vert^2\leq \frac{C_g}{b}.
\end{equation*}

We now state the finite-sample convergence result for the independently driven empirical estimator.
\begin{theorem}\label{theorem:MC}
    Suppose that Assumptions \ref{assumption:potential function} and \ref{assumption:test function} hold, $\mathbb{E}\Vert X_0\Vert^2<\infty$, and the step size satisfies the conditions of Lemma \ref{lemma:E Psi_a_R MC upper bound} and Theorem \ref{theorem:W2 distance}. Let $X_0\sim \mu_0$ and denote $V_0=\mathbb{E}\Vert X_0-\mathbb{E}X_0\Vert^2$. Then, for every $n\geq 1$,
    \begin{align}
        \left[ \mathbb{E} \left\vert \widehat{\pi}_n(f) - \pi(f) \right\vert^2 \right]^{1/2} &\leq \frac{L_f}{1 - q_b} \sqrt{\frac{2hd}{n} + \frac{h^2 C_g}{bn} + \frac{q_b^2 (1 - q_b^n)^2 V_0}{n^2}} \notag\\
        &+ L_f \frac{q_b (1 - q_b^n)}{n (1 - q_b)} W_2(\mu_0, \pi) + L_f B_{h, \nu, b},\label{eq:0th-MC-MC(b)}
    \end{align}
   where $q_b$ is the contraction coefficient defined in Lemma \ref{lemma:E Psi_a_R MC upper bound}, $C_g$ is the constant satisfying \eqref{eq:C_g}, and $B_{h, \nu, b}$ is defined in Theorem \ref{theorem:W2 distance}.
\end{theorem}
\begin{proof}
    For the independently driven chain \eqref{eq:MC discretization SDE}, $X_0,\xi_1,R_1,\xi_2,R_2,\cdots$ are mutually independent. This recursion has transition kernel $P_{h,\nu,b}$. We decompose the total $L^2$ error into a fluctuation term and a deterministic bias term,
    \begin{equation*}
        \Vert \widehat{\pi}_n(f) - \pi(f) \Vert_{L^2} \leq \sqrt{\mathrm{Var}(\widehat{\pi}_n(f)) }+ \vert\mathbb{E}\widehat{\pi}_n(f) - \pi(f)\vert.
    \end{equation*}
    To control the variance, we apply the Efron-Stein inequality \cite{steele1986efron} by replacing each input separately by an independent copy.

    Let $X_0'$ be an  independent copy of $X_0$. For each $i=1,\cdots,n$, let $\xi_i'$ and $R_i'$ be independent copies of $\xi_i$ and $R_i$, respectively, with all copied variables mutually independent and independent of the original inputs. Let $\widehat{\pi}_n^{(0)}(f)$ denote the empirical estimator obtained by replacing only $X_0$ with $X_0'$. Similarly, let $\widehat{\pi}_n^{(\xi_i)}(f)$ denote the estimator obtained by replacing only $\xi_i$ with $\xi_i'$, and let $\widehat{\pi}_n^{(R_i)}(f)$ denote the estimator obtained by replacing only $R_i$ with $R_i'$.

    Since $X_0,\xi_1,R_1,\xi_2,R_2,\cdots$ are independent inputs of $\widehat{\pi}_n(f)$, the Efron-Stein inequality gives 
    \begin{align*}
        \mathrm{Var}(\widehat{\pi}_n(f)) &\leq \frac{1}{2} \mathbb{E} \left\vert  \widehat{\pi}_n(f) - \widehat{\pi}_n^{(0)}(f) \right\vert ^2 \\
        &\quad + \frac{1}{2} \sum_{i=1}^n \mathbb{E} \left\vert  \widehat{\pi}_n(f) - \widehat{\pi}_n^{(\xi_i)}(f) \right\vert ^2 \\
        &\quad + \frac{1}{2} \sum_{i=1}^n \mathbb{E} \left\vert  \widehat{\pi}_n(f) - \widehat{\pi}_n^{(R_i)}(f) \right\vert ^2.
    \end{align*}
    We shall repeatedly use the contraction property of Lemma \ref{lemma:E Psi_a_R MC upper bound}. Suppose that two states $Y_s$ and $Y_s'$ at time $s$ are subsequently driven by the same Langevin innovations and the same zeroth-order randomizations. Repeated application of Lemma \ref{lemma:E Psi_a_R MC upper bound} gives $\mathbb{E} \Vert Y_k - Y_k'\Vert ^2 \leq q_b^{2(k-s)} \mathbb{E} \Vert Y_s - Y_s'\Vert ^2, \quad k \geq s$. Since $f$ is $L_f$-Lipschitz
    \begin{equation*}
        \left[ \mathbb{E} \vert f(Y_k) - f(Y_k')\vert ^2 \right]^{1/2} \leq L_f\left( \mathbb{E} \Vert Y_k - Y_k'\Vert ^2 \right)^{1/2} \leq L_f q_b^{k-s} \left( \mathbb{E} \Vert Y_s - Y_s'\Vert ^2 \right)^{1/2}.
    \end{equation*}
    We first consider the contribution of the initial state. Let $X_k^{(0)}$ denote the trajectory obtained from $X_0'$, with all subsequent innovations and zeroth-order randomizations shared with the original trajectory. Since $X_0$ and $X_0'$ are independent and identically distributed,
    \begin{align*}
        \mathbb{E} \Vert X_0 - X'_0\Vert ^2 &= \mathbb{E} \Vert (X_0 - \mathbb{E}X_0) - (X'_0 - \mathbb{E}X_0)\Vert ^2\\
        &=2\mathbb{E}\Vert X_0 - \mathbb{E}X_0\Vert ^2\\
        &= 2V_0.
    \end{align*}
    Hence
    \begin{equation*}
        \left(\mathbb{E}\left\Vert X_k - X_k^{(0)}\right\Vert^2\right)^{1/2} \leq q_b^k \sqrt{2V_0}.
    \end{equation*}
    By the $L_f$-Lipschitz property of $f$ and Minkowski's inequality
    \begin{align*}
        \left[ \mathbb{E} \left\vert  \widehat{\pi}_n(f) - \widehat{\pi}_n^{(0)}(f) \right\vert ^2 \right]^{1/2} 
        &\leq \frac{1}{n} \sum_{k=1}^n \left[ \mathbb{E} \left\vert  f(X_k) - f(X_k^{(0)}) \right\vert ^2 \right]^{1/2} \\
        &\leq L_f\frac{\sqrt{2V_0}}{n} \sum_{k=1}^n q_b^k \\
        &= L_f\frac{q_b(1 - q_b^n)}{n(1 - q_b)} \sqrt{2V_0}.
    \end{align*}
    Therefore,
    \begin{equation*}
        \frac{1}{2} \mathbb{E} \left\vert  \widehat{\pi}_n(f) - \widehat{\pi}_n^{(0)}(f) \right\vert ^2 \leq L_f^2 \frac{q_b^2(1 - q_b^n)^2 V_0}{n^2(1 - q_b)^2}.
    \end{equation*}
    We next consider the replacement of the $i$-th Langevin innovation. Let $X_k^{(\xi_i)}$ denote the corresponding perturbed trajectory. Then $X_k^{(\xi_i)}=X_k,\ k<i$. At the $i$-th step, the two trajectories have the same state $X_{i-1}$ and the same zeroth-order randomization $R_i$. Hence the drift terms cancel and $X_i-X_i^{(\xi_i)}=\sqrt{2h}(\xi_i-\xi_i')$. Since $\xi_i$ and $\xi_i'$ are independent $\mathcal{N}(0,I_d)$ random vectors,
    \begin{equation*}
        \mathbb{E} \left\Vert X_i - X_i^{(\xi_i)}\right\Vert^2 = 2h \mathbb{E} \left\Vert\xi_i - \xi_i'\right\Vert^2 = 2h \left( \mathbb{E} \left\Vert\xi_i\right\Vert^2 + \mathbb{E} \Vert\xi_i'\Vert^2 \right) = 4hd.
    \end{equation*}
    Thus, for every $k\geq i$,
    \begin{equation*}
        \left( \mathbb{E} \left\Vert X_k - X_k^{(\xi_i)}\right\Vert^2 \right)^{1/2} \leq 2\sqrt{hd} \, q_b^{k-i}.
    \end{equation*}
    It follows that 
    \begin{equation*}
        \left[ \mathbb{E} \left\vert  \widehat{\pi}_n(f) - \widehat{\pi}_n^{(\xi_i)}(f) \right\vert ^2 \right]^{1/2} \leq L_f \frac{2\sqrt{hd}}{n} \sum_{k=i}^n q_b^{k-i} \leq L_f \frac{2\sqrt{hd}}{n(1 - q_b)}.
    \end{equation*}
    Consequently,
    \begin{equation*}
        \frac{1}{2} \sum_{i=1}^n \mathbb{E}\left\vert  \widehat{\pi}_n(f) - \widehat{\pi}_n^{(\xi_i)}(f) \right\vert ^2 \leq \frac{1}{2} L_f^2 \sum_{i=1}^n \frac{4hd}{n^2(1 - q_b)^2} = L_f^2 \frac{2hd}{n(1 - q_b)^2}.
    \end{equation*}
    It remains to control the contribution of the zeroth-order randomizations. Let $X_k^{(R_i)}$ denote the trajectory obtained by replacing only $R_i$ with its independent copy $R_i'$. Again, $X_k^{(R_i)}=X_k,\ k<i$, whereas at time $i$,
    \begin{equation*}
        X_i - X_i^{(R_i)} = -h \left[ \widehat{g}_{\nu,b}(X_{i-1}; R_i) - \widehat{g}_{\nu,b}(X_{i-1}; R'_i) \right].
    \end{equation*}
    Conditional on $X_{i-1}$, the two random vectors $\widehat{g}_{\nu,b}(X_{i-1}; R_i)$ and $\widehat{g}_{\nu,b}(X_{i-1}; R_i')$ are independent and identically distributed, and both have conditional expectation $\nabla U_\nu (X_{i-1})$. Therefore,
    \begin{align*}
        &\mathbb{E}_{R_i,R_i'} \left[ \left\Vert  \widehat{g}_{\nu,b}(X_{i-1}; R_i) - \widehat{g}_{\nu,b}(X_{i-1}; R'_i) \right\Vert ^2 \middle\vert  X_{i-1} \right] \\
        =& 2 \mathbb{E}_{R_i} \left[ \left\Vert  \widehat{g}_{\nu,b}(X_{i-1}; R_i) - \nabla U_\nu(X_{i-1}) \right\Vert ^2 \middle\vert  X_{i-1} \right].
    \end{align*}
    By Lemma \ref{lemma:X_k second moment} and the definition of $C_g$, 
    \begin{equation*}
        \mathbb{E} \left\Vert  \widehat{g}_{\nu,b}(X_{i-1}; R_i) - \nabla U_\nu(X_{i-1}) \right\Vert ^2 \leq \frac{C_g}{b}.
    \end{equation*}
    Hence
    \begin{equation*}
        \mathbb{E} \left\Vert  X_i - X_i^{(R_i)} \right\Vert ^2 \leq \frac{2h^2 C_g}{b}.
    \end{equation*}
    Applying the contraction estimate from time $i$ onward gives, for $k\geq i$,
    \begin{equation*}
        \left( \mathbb{E} \left\Vert X_k - X_k^{(R_i)} \right\Vert^2 \right)^{1/2} \leq h \sqrt{\frac{2C_g}{b}} q_b^{k-i}.
    \end{equation*}
    Therefore, 
    \begin{equation*}
        \left[\mathbb{E} \left\vert \widehat{\pi}_n(f) - \widehat{\pi}_n^{(R_i)}(f) \right\vert^2\right]^{1/2} \leq L_f \frac{h}{n} \sqrt{\frac{2C_g}{b}} \sum_{k=i}^n q_b^{k-i}\leq L_f \frac{h}{n(1-q_b)} \sqrt{\frac{2C_g}{b}}.
    \end{equation*}
    Thus,
    \begin{equation*}
        \frac{1}{2} \sum_{i=1}^n \mathbb{E} \left\vert  \widehat{\pi}_n(f) - \widehat{\pi}_n^{(R_i)}(f) \right\vert ^2 \leq \frac{1}{2} L_f^2 \sum_{i=1}^n \frac{2h^2 C_g}{bn^2(1-q_b)^2}=L_f^2\frac{h^2 C_g}{bn(1-q_b)^2}.
    \end{equation*}
    Combining the three contributions in the Efron-Stein inequality yields
    \begin{equation*}
        \sqrt{\mathrm{Var}(\widehat{\pi}_n(f))} \leq \frac{L_f}{1 - q_b} \sqrt{\frac{2hd}{n} + \frac{h^2 C_g}{bn} + \frac{q_b^2 (1 - q_b^n)^2 V_0}{n^2}}.
    \end{equation*}

    We next bound the deterministic bias. Note that Lemma \ref{lemma:E Psi_a_R MC upper bound} implies that the transition kernel $P_{h,\nu,b}$ is contractive in $W_2$. Indeed, let $\mu$ and $\eta$ be probability measures on $\mathbb{R}^d$ with finite second moments, and $\gamma\in \Gamma(\mu,\eta)$. Couple the one-step transitions from $x$ and $y$ by using the same Langevin innovation and the same zeroth-order randomization. Lemma \ref{lemma:E Psi_a_R MC upper bound} then implies
    \begin{align*}
        W_2^2(\mu P_{h,\nu,b}, \eta P_{h,\nu,b})
        &\leq \int_{\mathbb{R}^d \times \mathbb{R}^d} \mathbb{E} \left\Vert  \Psi_{a,R}(x) - \Psi_{a,R}(y) \right\Vert ^2 \gamma(dx, dy) \\
        &\leq q_b^2 \int_{\mathbb{R}^d \times \mathbb{R}^d} \Vert x - y\Vert ^2 \gamma(dx, dy),
    \end{align*}
    where the expectation also includes the common Gaussian innovation. Taking the infimum over $\gamma\in \Gamma(\mu,\eta)$ gives $W_2(\mu P_{h,\nu,b}, \eta P_{h,\nu,b}) \leq q_b W_2(\mu, \eta)$.
    By iteration,
    \begin{equation*}
        W_2(\mu P_{h,\nu,b}^k, \eta P_{h,\nu,b}^k) \leq q_b^k W_2(\mu, \eta), \  k \geq 1.
    \end{equation*}
    Since $X_k \sim \mu_0 P_{h,\nu,b}^k$ and $f$ is $L_f$-Lipschitz, the Kantorovich-Rubinstein inequality together with $W_1\leq W_2$ yields
    \begin{align*}
        \vert  \mathbb{E}f(X_k) - \pi(f)\vert  &= \vert \mu_0 P_{h,\nu,b}^k(f) - \pi(f)\vert  \leq L_f W_2\left(\mu_0 P_{h,\nu,b}^k, \pi\right)\\
        &\leq L_f W_2 \left( \mu_0 P_{h, \nu, b}^k , \pi P_{h, \nu, b}^k \right)+ L_f W_2 \left( \pi P_{h, \nu, b}^k, \pi \right)\\
        &\leq L_f q_b^k W_2(\mu_0,\pi)+ L_f B_{h,\nu,b}.
    \end{align*}
    Averaging over $k=1,\cdots,n$, we obtain
    \begin{align*}
        \vert \mathbb{E}\widehat{\pi}_n(f) - \pi(f)\vert 
        &\leq \frac{1}{n} \sum_{k=1}^n \vert \mathbb{E}f(X_k) - \pi(f)\vert  \\
        &\leq \frac{1}{n} L_f \sum_{k=1}^n q_b^k W_2(\mu_0, \pi) + L_f B_{h, \nu, b} \\
        &= L_f \frac{q_b(1 - q_b^n)}{n(1 - q_b)} W_2(\mu_0, \pi) + L_f B_{h, \nu, b}.
    \end{align*}
    Combining the variance and bias bounds finally gives \eqref{eq:0th-MC-MC(b)}.
    
\end{proof}

\subsection{Main Convergence Result for the CUD-Driven Estimator}
We now analyze the CUD-driven empirical estimator using the finite-window reduction of Liu \cite{liu2023langevin}. Contractivity allows the growing-history trajectory to be approximated by a fixed-window functional of recent CUD innovations. In the zeroth-order setting, the window also contains independently randomized gradient directions; we therefore average over these directions before applying the discrepancy argument and control the remaining fluctuation separately.

This separation makes explicit which part of the argument comes from the CUD structure and which part is specific to the zeroth-order extension.

Consider the empirical estimator defined in equation \eqref{eq:widehat_pi_n(f)}, fix a positive integer $l$, let $w=(a_1,\cdots,a_l)\in (0,1)^{dl}$, $r=(r_1,\cdots,r_l)$, and define the $l$-step finite-window functional
\begin{equation*}
    Q_l(w,r)=\int f\left(\Psi_{a_l,r_l}\circ \cdots\circ \Psi_{a_1,r_1}(x)\right)\pi(dx).
\end{equation*}
Averaging over the zeroth-order randomizations inside the window gives
\begin{equation}\label{eq:H_l}
    H_l(w)=\mathbb{E}_{R_{1:l}}Q_l(w,R_{1:l})
\end{equation}
where $R_{1:l}=(R_1,\cdots,R_l)$.

\begin{assumption}\label{assumption:finite variation}
    For each fixed window length $l$, the function $H_l$ has finite variation in the sense of Hardy–Krause, i.e.,
    \begin{equation*}
        V_{\mathrm{HK}}(H_l)<\infty.
    \end{equation*}
\end{assumption}

Assumption \ref{assumption:finite variation} is the zeroth-order counterpart of the finite-variation condition used in the finite-window analysis of exact-gradient Langevin quasi-Monte Carlo (LQMC) \cite{liu2023langevin}. An important distinction is that the present assumption is imposed on the deterministic averaged functional $H_l$, obtained after integrating out the zeroth-order randomizations, rather than on the random functional $Q_l$ itself. General sufficient conditions for finite Hardy–Krause variation under smooth transformations are discussed, for example, by Basu and Owen \cite{basu2016transformations}.

\begin{corollary}\label{corollary:H_1}
    Suppose that Assumptions \ref{assumption:potential function} and \ref{assumption:test function} hold and that $hM<1$. Recall \eqref{eq:target density}, and assume additionally that 
    \begin{equation*}
        \pi \in C^d(\mathbb{R}^d), \quad D^\alpha \pi \in L^1(\mathbb{R}^d), \quad \vert\alpha\vert \leq d,
    \end{equation*}
    where $D^\alpha$ denotes the derivative associated with the multi-index $\alpha$ and there exists $c\in\mathbb{R}$ such that $f-c\in L^1(\mathbb{R}^d)$.

    For $X\sim \pi$, independent of $R$, define
    \begin{equation*}
        Y_b = X - h \widehat{g}_{\nu,b}(X; R), \quad Y_{\infty} = X - h \nabla U_\nu(X),
    \end{equation*}
    and
    \begin{equation*}
        H_{1,b}(a) = \mathbb{E} \left[ f\left( Y_b + \sqrt{2h} \, \Phi^{-1}(a) \right) \right],
        H_{1,\infty}(a) = \mathbb{E} \left[ f\left( Y_\infty + \sqrt{2h} \, \Phi^{-1}(a) \right) \right].
    \end{equation*}
    Recall \eqref{eq:H_l}, we have $H_{1,b}=H_1$. Set
    \begin{equation*}
        C_{\mathrm{zo}} := 2Md(d+2) + \frac{M^2\nu^2}{2}d(d+2)(d+4).
    \end{equation*}
    Then $H_{1,\infty}$ admits a continuous extension to $[0,1]^d$ and has finite Hardy-Krause variation on $[0,1]^d$, with 
    \begin{equation*}
        V_{\mathrm{HK}}(H_{1,\infty}) \leq \Vert f - c\Vert_{L^1(\mathbb{R}^d)} \Vert\partial_1 \cdots \partial_d p_{\infty}\Vert_{L^1(\mathbb{R}^d)} < \infty,
    \end{equation*}
    where $p_\infty$ is the density of $Y_\infty$. Moreover,
    \begin{equation*}
        \Vert H_{1,b} - H_{1,\infty}\Vert_{\infty} \leq h L_f\sqrt{\frac{C_{\mathrm{zo}}}{b}}.
    \end{equation*}
    Consequently, for any point set  $P_N = \{a_1, \ldots, a_N\} \subset (0, 1)^d $ with star discrepancy $D_N^*$,
    \begin{equation*}
        \left\vert \frac{1}{N} \sum_{i=1}^N H_{1,b}(a_i) - \int_{[0,1]^d} H_{1,b}(a) \, da \right\vert \leq V_{\mathrm{HK}}(H_{1,\infty}) D_N^* + 2L_fh \sqrt{\frac{C_{\mathrm{zo}}}{b}}.
    \end{equation*}
\end{corollary}
\begin{proof}
    By Lemma \ref{lemma:g_nu second moment} and $\mathbb{E}_{\pi} \Vert\nabla U(X)\Vert^2 \leq M d$, 
    \begin{equation*}
        \mathbb{E} \left\Vert \widehat{g}_{\nu, b}(X; R) - \nabla U_{\nu}(X) \right\Vert^2 \leq \frac{C_{\mathrm{zo}}}{b}.
    \end{equation*}
    Hence $\mathbb{E} \Vert Y_b - Y_\infty \Vert^2 \leq \frac{h^2 C_{\mathrm{zo}}}{b}$, and the $L_f$-Lipschitz property of $f$ yields
    \begin{equation*}
        \Vert H_{1,b} - H_{1,\infty}\Vert_{\infty} \leq L_f h \sqrt{\frac{C_{\mathrm{zo}}}{b}}.
    \end{equation*}
    It remains to establish the Hardy-Krause regularity of $H_{1,\infty}$ on the unit cube. Define $T_{\infty}(x) = x - h \nabla U_{\nu}(x)$. Gaussian smoothing preserves the Hessian bounds in Assumption \ref{assumption:potential function}, so $mI_d\preceq\nabla^2U_\nu(x)\preceq MI_d$. Since $hM<1$, 
    \begin{equation*}
        DT_{\infty}(x) = I_d - h\nabla^2 U_\nu(x) \succeq (1-hM)I_d.
    \end{equation*}
    Moreover, for each $y\in\mathbb{R}^d$, the map $x \mapsto y + h \nabla U_\nu(x)$ is a contraction. Thus $T_\infty$is a global diffeomorphism of $\mathbb{R}^d$; denote its inverse by $S_\infty$.

    Let $\varphi_\nu$ denote the density of $\mathcal{N}(0,\nu^2I_d)$. Since $U_\nu=U * \varphi_\nu$, Gaussian smoothing makes $U_\nu$ smooth even when $U$ is assumed only twice continuously differentiable in Assumption \ref{assumption:potential function}. In particular, for $k\geq 3$,
    \begin{equation*}
        D^k U_\nu = (D^2 U) * D^{k-2} \varphi_\nu,
    \end{equation*}
    so the higher-order derivatives of $T_\infty$, and consequently those of $S_\infty$ of every fixed order, are bounded. The change-of-variables formula therefore gives
    \begin{equation*}
        p_\infty(y) = \pi(S_\infty(y)) \det DS_\infty(y).
    \end{equation*}
    Here $\det DS_\infty(y)>0$, since $DS_\infty(y)=[DT_\infty(S_\infty(y))]^{-1}$ is positive definite.

    Using the assumed $L^1$-regularity of $\pi$, the chain rule, and the change of variables $y=T_\infty(x)$, we obtain $D^\alpha p_\infty \in L^1(\mathbb{R}^d), \ \vert\alpha\vert \leq d$, and in particular $\Vert\partial_1 \cdots \partial_d p_\infty\Vert_{L^1} < \infty$.

    Now let
    \begin{equation*}
        G_{\infty}(z) = \mathbb{E}[f(Y_{\infty} + z)], \quad r = f - c, \quad \check{p}_{\infty}(x) = p_{\infty}(-x).
    \end{equation*}
    Then $G_{\infty} - c = r * \check{p}_{\infty} \in C_0(\mathbb{R}^d)$, so $G_\infty(z)\rightarrow c$ as $\Vert z\Vert\rightarrow\infty$. Consequently, $H_{1,\infty}(a) = G_{\infty}\left(\sqrt{2h} \Phi^{-1}(a)\right)$ extends continuously to $[0,1]^d$, and every proper face entering the standard $\mathbf{1}$-anchored Hardy-Krause variation is constant. 

    Recall that the Hardy–Krause variation on $[0,1]^d$ is defined as the sum of the Vitali variations over all faces anchored at the point $\mathbf{1}=(1,\ldots,1)$, see, e.g., \cite{basu2016transformations}. Specifically,
    \begin{equation*}
        V_{\text{HK}}(g) = \sum_{\emptyset \neq u \subseteq \{1, \dots, d\}} V^{(u)}(g),
    \end{equation*}
    where $V^{(u)}(g)$ denotes the Vitali variation of the restriction of $g$ to the face corresponding to the coordinate subset $u$, with all remaining coordinates fixed at the anchor point $\mathbf{1}$. Since every proper face entering the standard $\mathbf{1}$-anchored Hardy-Krause variation is constant, only the full-dimensional Vitali variation remains.
    
    Denote $s=\sqrt{2h},q_j=\Phi^{-1}(a_j)$, and $z_j=sq_j$, a change of variables gives
    \begin{equation*}
        \int_{(0,1)^d} \vert\partial_1 \cdots \partial_d H_{1,\infty}(a)\vert  da = \int_{\mathbb{R}^d} \vert\partial_1 \cdots \partial_d G_\infty(z)\vert dz.
    \end{equation*}
    Since $\partial_1 \cdots \partial_d G_\infty = r * \partial_1 \cdots \partial_d \check{p}_\infty$, where $r=f-c$, the full-dimensional Vitali variation satisfies
    \begin{align*}
        V_{\text{HK}}(H_{1,\infty}) &= \int_{\mathbb{R}^d} \vert\partial_1 \cdots \partial_d G_\infty(z)\vert dz \\
        &= \int_{\mathbb{R}^d} \vert(r * \partial_1 \cdots \partial_d \check{p}_\infty)(z)\vert dz\\
        &\leq \Vert f - c\Vert_{L^1} \Vert\partial_1 \cdots \partial_d \check{p}_\infty\Vert_{L^1},
    \end{align*}
    where the last inequality uses Young's inequality.
    
    Finally, applying the Koksma--Hlawka inequality to $H_{1,\infty}$ and using the preceding uniform comparison twice gives
    \begin{equation*}
        \left\vert \frac{1}{N} \sum_{i=1}^N H_{1,b}(a_i) - \int_{[0,1]^d} H_{1,b}(a) da \right\vert \leq V_{\mathrm{HK}}(H_{1,\infty}) D_N^* + 2 \Vert H_{1,b} - H_{1,\infty} \Vert_{\infty},
    \end{equation*}
    which proves the result.
\end{proof}

\begin{remark}
    Corollary \ref{corollary:H_1} uses Hardy-Krause variation only on the standard unit cube; no variation notion on $\mathbb{R}^d$ is required. Importantly, the corollary does not assert that $H_{1,b}$ itself has finite Hardy-Krause variation. Instead, the finite-$b$ zeroth-order randomization is isolated in the comparison term $O(hb^{-1/2})$, while the Koksma--Hlawka inequality is applied only to the deterministic infinite direction functional $H_{1,\infty}$. Thus, for fixed $b$, this comparison term does not vanish as $N\rightarrow\infty$; an asymptotic argument based solely on this comparison requires $b=b_N\rightarrow\infty$.

    The additional density regularity required in Corollary \ref{corollary:H_1} is automatic under Assumption \ref{assumption:potential function} when $d\leq 2$. Indeed, strong convexity implies 
    \begin{equation*}
        U(x)\geq U(x^*)+\frac{m}{2}\Vert x-x^*\Vert^2,
    \end{equation*}
    so $\pi(x)$ has Gaussian tails. Moreover, $M$-Lipschitz continuity of $\nabla U$ implies at most linear growth of $\nabla U(x)$, while the Hessian is uniformly bounded. Since the first- and second-order derivatives of $\pi(x)=Z^{-1}e^{-U(x)}$ are finite sums of products of derivatives of $U$ and $e^{-U}$, these derivatives are integrable under the Gaussian tail bound. Hence $D^\alpha \pi\in L^1(\mathbb{R}^d)$ for all $\vert\alpha\vert\leq d$ when $d\leq 2$. For $d\geq 3$, a convenient sufficient condition is
    \begin{equation*}
        U \in C^d(\mathbb{R}^d),\ \sup_{x \in \mathbb{R}^d} \Vert D^k U(x)\Vert_{\mathrm{op}} < \infty, \ k = 3, \cdots, d.
    \end{equation*}
    Together with Assumption \ref{assumption:potential function}, repeated differentiation of $e^{-U}$ then shows that every $D^\alpha \pi, \vert\alpha\vert\leq d$, is bounded by a polynomial in $\Vert x\Vert$ times a Gaussian tail and is therefore integrable. Related sufficient conditions for Hardy–Krause regularity of transformed integrands can be found in \cite{basu2016transformations}.
\end{remark}

For $k=l,\cdots,n$, introduce the overlapping CUD blocks $$w_k^{(l)}=(a_{k-l+1},\cdots,a_k)\in (0,1)^{dl},$$ and denote their star discrepancy by $D_{n,l}^*=D^*\left(\left\{w_k^{(l)}:k=l,\cdots,n \right\}\right)$.

\begin{lemma}\label{lemma:star discrepancy}
    Consider the randomized LFSR-based array-CUD construction. For every fixed $l$, there exists a constant $C_\mathrm{CUD}$, independent of $n$, such that
    \begin{equation*}
        D_{n,l}^*\leq C_{\mathrm{CUD}}n^{-1}(\log n)^{dl+1}\log\log n.
    \end{equation*}
\end{lemma}
\begin{proof}
    This result follows from the discrepancy properties of LFSR-based digital constructions; see Niederreiter \cite{niederreiter1992random} and Liu \cite{liu2023langevin}.
\end{proof}
This block-discrepancy estimate is the property required by the finite-memory CUD analysis below. For the randomized LFSR-based array-CUD construction considered in this paper, such a bound is available under the corresponding period, primitive-polynomial, offset, and coprimality conditions; see Niederreiter \cite{niederreiter1992random} and its application to Langevin QMC in Liu \cite{liu2023langevin}. 

We can now state the principal finite-sample result.

\begin{theorem}\label{theorem:E_pi(f)}
    Suppose that Assumptions \ref{assumption:potential function},\ref{assumption:test function}, and \ref{assumption:finite variation} hold,  $\mathbb{E}\Vert X_0\Vert^2<\infty$, and  the step size satisfies the conditions of Lemma \ref{lemma:E Psi_a_R MC upper bound} and Theorem \ref{theorem:W2 distance}. Let $l\geq 1$ be fixed and $n\geq 2l$. Then, 
    \begin{align*}
        \left[\mathbb{E}\vert \widehat{\pi}_n(f)-\pi(f)\vert^2\right]^{1/2}
        \leq&\frac{2\Vert f\Vert_{\infty}(l-1)}{n}+ L_f C_Xq_b^l+L_f \sqrt{\frac{2(2l-1)h^2C_g}{1-q_b^2}\frac{1}{bn}}\\
        &+V_{\mathrm{HK}}(H_l)C_{\mathrm{CUD}}n^{-1}(\log n)^{dl+1}\log\log n+L_f B_{h,\nu,b}.
    \end{align*}

    In the one-step case $l=1$, Assumption \ref{assumption:finite variation} may alternatively be replaced by the conditions of Corollary \ref{corollary:H_1}. In that case, the fourth term in the bound is replaced by $V_{\mathrm{HK}}(H_{1,\infty})C_{\mathrm{CUD}}n^{-1}(\log n)^{d+1}\log\log n + 2L_fh\sqrt{\frac{C_{\mathrm{zo}}}{b}}$.
\end{theorem}
\begin{proof}
    We decompose the error into finite-sample, memory-truncation, zeroth-order fluctuation, CUD quadrature, and Langevin approximation components as follows.

    Set $N=n-l+1$ and denote
    \begin{align*}
        T_n=\frac{1}{N}\sum_{k=l}^n f(X_k),\ Q_n=\frac{1}{N}\sum_{k=l}^n\widetilde{Q}_k,\
        H_n=\frac{1}{N}\sum_{k=l}^nH_l(w_k^{(l)}),\ I_l=\int H_l(w)dw,
    \end{align*}
    where $\widetilde{Q}_k=Q_l(w_k^{(l)},R_{k-l+1:k})$.

    The error can be decomposed as
    \begin{align*}
        \Vert \widehat{\pi}_n(f)-\pi(f)\Vert_{L^2}&\leq \Vert \widehat{\pi}_n(f)-T_n\Vert_{L^2}+\Vert T_n-Q_n\Vert_{L^2}+\Vert Q_n-H_n\Vert_{L^2}\\&\quad +\Vert H_n-I_l\Vert_{L^2} +\vert I_l-\pi(f)\vert.
    \end{align*}
    This five-term decomposition isolates the different mechanisms responsible for the total error.

    Step 1: For the first term, boundedness of $f$ gives
    \begin{align*}
        \vert \widehat{\pi}_n(f)-T_n\vert&\leq \left\vert\frac{1}{n}\sum_{k=1}^{l-1}f(X_k) \right\vert+ \left\vert\frac{1}{n}-\frac{1}{N}\right\vert \left\vert \sum_{k=l}^{n}f(X_k) \right\vert\\
        &\leq \frac{l-1}{n}\Vert f\Vert_{\infty}+\frac{n-N}{nN}(n-l+1)\Vert f\Vert_{\infty}\\
        &\leq \frac{2\Vert f\Vert_{\infty}(l-1)}{n}.
    \end{align*}

    Step 2: For $i\leq j$, denote $\Psi_{i:j}=\Psi_{a_j,R_j}\circ\cdots\circ\Psi_{a_i,R_i}$. Let $Y\sim\pi$ be independent of the simulated trajectory. By definition, $\widetilde{Q}_k=\mathbb{E}_Yf(\Psi_{k-l+1:k}(Y))$. 

    Let $\mathcal{F}_{k-l}=\sigma(X_0,R_1,\cdots,R_{k-l},\Delta_{\text{shift}})$. Then $X_{k-l}$ is $\mathcal{F}_{k-l}$-measurable. Conditional on $\mathcal{F}_{k-l}$, the CUD innovations $a_{k-l+1},\cdots,a_k$ are fixed, while $R_{k-l+1},\cdots,R_k$ remain independent fresh zeroth-order randomizations. Hence, conditional on $\mathcal{F}_{k-l}$ and $Y$, repeated application of Lemma \ref{lemma:E Psi_a_R MC upper bound} gives
    \begin{equation*}
        \mathbb{E}\left[\left.\Vert\Psi_{k-l+1:k}(X_{k-l})-\Psi_{k-l+1:k}(Y) \Vert^2\right\vert \mathcal{F}_{k-l},Y\right]\leq q_b^{2l}\Vert X_{k-l}-Y\Vert^2.
    \end{equation*}
    Taking expectations and using Lemma \ref{lemma:X_k second moment} therefore yields
    \begin{equation*}
        \mathbb{E}\Vert\Psi_{k-l+1:k}(X_{k-l})-\Psi_{k-l+1:k}(Y) \Vert^2\leq q_b^{2l}\mathbb{E}\Vert X_{k-l}-Y\Vert^2\leq C_X^2 q_b^{2l}.
    \end{equation*}
    Since $X_k=\Psi_{k-l+1:k}(X_{k-l})$, the $L_f$-Lipschitz property of $f$ and Jensen's inequality imply
    \begin{align*}
        \mathbb{E}\left\vert f(X_k)-\widetilde{Q}_k \right\vert^2
        &=\mathbb{E}\left\vert\mathbb{E}_Y[f(X_k)-f(\Psi_{k-l+1:k}(Y))] \right\vert^2\\
        &\leq \mathbb{E}\mathbb{E}_Y\left\vert f(X_k)-f(\Psi_{k-l+1:k}(Y)) \right\vert^2\\
        &\leq L_f^2 \mathbb{E}\mathbb{E}_Y\Vert X_k-\Psi_{k-l+1:k}(Y) \Vert^2\\
        &\leq L_f^2 C_X^2 q_b^{2l}.
    \end{align*}
    Applying Minkowski's inequality to the average therefore yields
    \begin{equation*}
        \Vert T_n-Q_n\Vert_{L^2}\leq\frac{1}{N}\sum_{k=l}^n \left\Vert f(X_k)-\widetilde{Q}_k \right\Vert_{L^2}\leq L_f C_X q_b^l.
    \end{equation*}
    
    Step 3: Define $Z_k=\widetilde{Q}_k-H_l\left(w_k^{(l)}\right)$. Conditional on the common random shift $\Delta_{\text{shift}}$, the entire CUD sequence \eqref{eq:a_k} and hence all blocks $w_k^{(l)}$ are deterministic. Therefore, $\mathbb{E}_R [Z_k\vert \Delta_{\text{shift}}]=0$. Moreover, conditional on $\Delta_{\text{shift}}$, the random variable $Z_k$ depends only on $R_{k-l+1},\cdots,R_k$. Since the zeroth-order randomizations are independent across iterations, $Z_j$ and $Z_k$ are conditionally independent whenever $\vert j-k\vert \geq l$. It follows from the conditional centering that
    \begin{align*}
        \mathbb{E}\left[\vert Q_n-H_n\vert^2\right]
        &=\mathbb{E}_{\Delta_{\text{shift}}}\left[\mathrm{Var}_R\left(\left.\frac{1}{N}\sum_{k=l}^n Z_k\right\vert \Delta_{\text{shift}}\right)\right]\\
        &=\frac{1}{N^2}\mathbb{E}_{\Delta_{\text{shift}}}\left[\sum_{j,k=l}^n\mathrm{Cov}_R(Z_j,Z_k\vert \Delta_{\text{shift}})\right].
    \end{align*}
    For the remaining pairs, using 
    \begin{equation*}
        \vert \mathrm{Cov}_R(Z_j,Z_k\vert\Delta_{\text{shift}})\vert\leq \frac{1}{2}[\mathrm{Var}_R(Z_j\vert\Delta_{\text{shift}})+\mathrm{Var}_R(Z_k\vert\Delta_{\text{shift}})],
    \end{equation*}
    and observing that each index can interact with at most $2l-1$ indices, we obtain
    \begin{equation*}
        \mathbb{E}\left[\vert Q_n-H_n\vert^2\right]\leq \frac{2l-1}{N^2}\sum_{k=l}^n\mathbb{E}_{\Delta_{\text{shift}}}\left[\mathrm{Var}_R\left(\left.\widetilde{Q}_k\right\vert\Delta_{\text{shift}}\right) \right].
    \end{equation*}

    It remains to control $\mathrm{Var}_R\left(\left.\widetilde{Q}_k\right\vert\Delta_{\text{shift}}\right)$. Fix $k$, and for $s\in \{k-l+1,\cdots,k\}$, replace $R_s$ by an independent copy $R_s'$, leaving all other zeroth-order randomizations unchanged. Let $\widetilde{Q}_k^{(s)}$ denote the resulting finite-window functional. Conditional on $\Delta_{\text{shift}}$, the variables $R_{k-l+1},\cdots,R_k$ remain mutually independent. Hence the conditional Efron-Stein inequality \cite{steele1986efron} gives
    \begin{equation}\label{eq:conditional Efron-Stein bound}
        \mathrm{Var}_R\left(\left.\widetilde{Q}_k\right\vert\Delta_{\text{shift}}\right)\leq \frac{1}{2}\sum_{s=k-l+1}^k\mathbb{E}_R\left[\left.\left(\widetilde{Q}_k-\widetilde{Q}_k^{(s)}\right)^2\right\vert\Delta_{\text{shift}}\right].
    \end{equation}
    To bound each summand, let $Y_0\sim \pi$, independent of all zeroth-order randomizations, and consider the two $l$-step trajectories initialized from the same $Y_0$, driven by the same CUD innovations and the same zeroth-order randomizations except that $R_s$ is replaced by $R_s'$ in the second trajectory. Denote the corresponding states by $Y_t$ and $Y_t'$. Since $\widetilde{Q}_k$ already integrates over its initial state, 
    \begin{equation*}
        \widetilde{Q}_k-\widetilde{Q}_k^{(s)}=\mathbb{E}_{Y_0}[f(Y_k)-f(Y_k')].
    \end{equation*}
    Therefore, Jensen's inequality and the $L_f$-Lipschitz property of $f$ imply
    \begin{align*}
        \mathbb{E}_R\left[\left.\left(\widetilde{Q}_k-\widetilde{Q}_k^{(s)}\right)^2\right\vert\Delta_{\text{shift}}\right]
        &\leq \mathbb{E}_{R,Y_0}\left[\left.\left\vert f(Y_k)-f(Y_k')\right\vert^2\right\vert\Delta_{\text{shift}}\right]\\
        &\leq L_f^2 \mathbb{E}_{R,Y_0}\left[\left.\left\Vert Y_k-Y_k'\right\Vert^2\right\vert\Delta_{\text{shift}}\right].
    \end{align*}
    The two trajectories coincide up to time $s-1$. Immediately after the update at time $s$,
    \begin{equation*}
        Y_s-Y_s'=-h\left[\widehat{g}_{\nu,b}(Y_{s-1};R_s)-\widehat{g}_{\nu,b}(Y_{s-1};R_s')\right].
    \end{equation*}
    From time $s+1$ onward, the two trajectories are driven synchronously by the same Langevin innovations and the same zeroth-order randomizations. Since Lemma \ref{lemma:E Psi_a_R MC upper bound} holds for every fixed Langevin innovation, repeated application of the mean-square contraction bound yields
    \begin{align*}
        &\mathbb{E}_{R,Y_0}\left[\left.\Vert Y_k-Y_k'\Vert^2\right\vert\Delta_{\text{shift}}\right]\\
        \leq& q_b^{2(k-s)}\mathbb{E}_{R,Y_0}\left[\left.\Vert Y_s-Y_s'\Vert^2\right\vert\Delta_{\text{shift}}\right]\\
        =&h^2q_b^{2(k-s)}\mathbb{E}_{R,Y_0}\left[\left.\Vert \widehat{g}_{\nu,b}(Y_{s-1};R_s)-\widehat{g}_{\nu,b}(Y_{s-1};R_s')\Vert^2\right\vert\Delta_{\text{shift}}\right].
    \end{align*}
    Conditional on $Y_{s-1}$, the randomizations $R_s$ and $R_s'$ are independent and identically distributed. Consequently,
    \begin{align*}
        &\mathbb{E}_{R_s,R_s'}\left[\left \Vert \widehat{g}_{\nu,b}(Y_{s-1};R_s)-\widehat{g}_{\nu,b}(Y_{s-1};R_s')\right\Vert^2\vert Y_{s-1},\Delta_{\text{shift}}\right]\\
        =&2\mathbb{E}_{R_s}\left[\left \Vert \widehat{g}_{\nu,b}(Y_{s-1};R_s)-\mathbb{E}\widehat{g}_{\nu,b}(Y_{s-1};R_s)\right\Vert^2\vert Y_{s-1},\Delta_{\text{shift}}\right]\\
        =&2\mathbb{E}_{R_s}\left[\left \Vert \widehat{g}_{\nu,b}(Y_{s-1};R_s)-\nabla U_\nu(Y_{s-1})\right\Vert^2\vert Y_{s-1},\Delta_{\text{shift}}\right]\\
        =&2\mathbb{E}_{R_s}\left[\left \Vert \widehat{g}_{\nu,b}(Y_{s-1};R_s)-\nabla U_\nu(Y_{s-1})\right\Vert^2\vert Y_{s-1}\right].
    \end{align*}
    where the last equality follows because $R_s$ is independent of the CUD randomization and of the past.
    By Lemma \ref{lemma:g_nu second moment},
    \begin{align*}
        &\mathbb{E}_{R_s,R_s'}\left[\left \Vert \widehat{g}_{\nu,b}(Y_{s-1};R_s)-\widehat{g}_{\nu,b}(Y_{s-1};R_s')\right\Vert^2\vert Y_{s-1},\Delta_{\text{shift}}\right]\\
        \leq & \frac{2}{b}\left[2(d+2)\Vert\nabla U(Y_{s-1})\Vert^2+\frac{M^2\nu^2}{2}d(d+2)(d+4) \right].
    \end{align*}
    Combining the above inequalities, we obtain
    \begin{align*}
        &\mathbb{E}_R\left[\left.\left(\widetilde{Q}_k-\widetilde{Q}_k^{(s)}\right)^2\right\vert\Delta_{\text{shift}}\right]\\
        \leq & L_f^2 \frac{2h^2}{b}q_b^{2(k-s)}\mathbb{E}_{R,Y_0}\left[\left.2(d+2)\Vert\nabla U(Y_{s-1})\Vert^2+\frac{M^2\nu^2}{2}d(d+2)(d+4) \right\vert\Delta_{\text{shift}}\right].
    \end{align*}
    Substitution into the conditional Efron-Stein bound \eqref{eq:conditional Efron-Stein bound} gives
    \begin{align*} 
        &\mathrm{Var}_R \left(\left. \widetilde Q_k \right\vert\Delta_{\text{shift}} \right) \\
        \leq& L_f^2 \frac{h^2}{b} \sum_{s=k-l+1}^k q_b^{2(k-s)} \mathbb{E}_{R,Y_0} \left[ \left. 2(d+2)\Vert\nabla U(Y_{s-1})\Vert^2 + \frac{M^2\nu^2}{2} d(d+2)(d+4) \right\vert \Delta_{\text{shift}} \right].
    \end{align*}
    At this stage, we average over the random CUD shift. By the definition of $C_g$ \eqref{eq:C_g}, taking expectation of above inequality with respect to $\Delta_{\text{shift}}$ yields
    \begin{equation*}
        \mathbb{E}_{\Delta_{\text{shift}}}\left[\mathrm{Var}_R \left(\left. \widetilde Q_k \right\vert\Delta_{\text{shift}} \right) \right]\leq L_f^2 \frac{h^2C_g}{b}\sum_{s=k-l+1}^k q_b^{2(k-s)} \leq L_f^2 \frac{h^2C_g}{b(1-q_b^2)}.
    \end{equation*}
    Combining the preceding estimates, since $n\geq 2l$ implies $N=n-l+1\geq \frac{n}{2}$, it follows that 
    \begin{equation*}
        \Vert Q_n-H_n\Vert_{L^2}\leq L_f \sqrt{\frac{2(2l-1)h^2C_g}{(1-q_b^2)bn}}.
    \end{equation*}

    Step 4: For the fourth term, the Koksma-Hlawka inequality \cite{dick2013high,aistleitner2014functions}, together with Lemma \ref{lemma:star discrepancy} gives
    \begin{equation*}
        \Vert H_n-I_l\Vert_{L^2}\leq V_{\mathrm{HK}}(H_l)C_{\mathrm{CUD}}n^{-1}(\log n)^{dl+1}\log\log n.
    \end{equation*}

    Step 5: By Fubini's theorem and the definition of the auxiliary transition kernel $P_{h,\nu,b}$,
    \begin{equation*}
        \int H_l(w)dw=\int \mathbb{E}_R\int f(\Psi_{1:l}(x))\pi(dx)dw= \mathbb{E}\int f(\Psi_{1:l}(x))\pi(dx)=\pi P_{h,\nu,b}^l(f).
    \end{equation*}
    Because $f$ is $L_f$-Lipschitz,
    \begin{equation*}
        \vert \pi P_{h,\nu,b}^l(f)-\pi(f)\vert \leq L_f W_1(\pi P_{h,\nu,b}^l,\pi)\leq L_f W_2(\pi P_{h,\nu,b}^l,\pi)\leq L_f B_{h,\nu,b}.
    \end{equation*}

    Combining these five steps proves the theorem.
\end{proof}

\begin{remark}
    The five terms in Theorem \ref{theorem:E_pi(f)} correspond to finite-sample correction, memory truncation, zeroth-order fluctuation, CUD quadrature, and Langevin approximation, respectively. Relative to the exact-gradient finite-window analysis in \cite{liu2023langevin}, the additional stochastic term accounts for finite direction gradient estimation. Compared with the independently driven analysis in Theorem \ref{theorem:MC}, the CUD analysis replaces the $O(n^{-1/2})$ fluctuation from independent Langevin innovations with a deterministic discrepancy term of order $n^{-1}(\log n)^{dl+1}\log\log n$ for fixed $l$. The zeroth-order fluctuation term remains separate, so this improvement alone does not imply a faster overall convergence rate.

    The window length $l$ is an analytical parameter and does not affect the simulated recursion. Increasing $l$ reduces memory truncation geometrically but increases the CUD block dimension and the finite-sample and zeroth-order fluctuation bounds. Its choice therefore balances these competing effects. Since $V_{\mathrm{HK}}(H_l)$ is generally unavailable explicitly, the bound provides theoretical guidance for this balance rather than an explicit optimal choice.
\end{remark}

\section{Experiments}\label{sec:Experiment}
We evaluate the proposed zeroth-order Langevin methods on Bayesian logistic regression and Lotka-Volterra parameter inference. The logistic regression posterior satisfies the strong-convexity and smoothness assumptions of Section \ref{sec:Theory}, while the Lotka-Volterra posterior provides an ODE-based application beyond these assumptions. The experiments examine the effects of LFSR-based CUD innovations, zeroth-order direction sampling, and computational cost on posterior integration accuracy.

\subsection{Experimental Protocol}\label{subsec:Error criteria and computational cost}
The first-order benchmarks use the Langevin update \eqref{eq:discretization SDE} and the zeroth-order methods replace the gradient by the symmetric random-direction estimator \eqref{eq:MC g_nu_b}. For MC innovations, the vectors $\xi_{k+1}$ are independent standard Gaussian variables. For CUD innovations, they are obtained by applying the inverse standard normal distribution function componentwise to randomized array-CUD inputs. The array-CUD construction follows the full-period linear-feedback shift register approach described in \cite{liu2023langevin,niederreiter1992random}. Independent random shifts are used across replications.

The zeroth-order directions are generated either from independent standard Gaussian variables or from randomized Sobol' points transformed componentwise to Gaussian variables. We also include a single-direction variant in which the direction and the Langevin innovation are jointly generated from randomized array-CUD inputs. Table \ref{tab:methods_comparison} summarizes the methods we use.

\begin{table}[htbp]
    \centering
    \begin{threeparttable} 
        \caption{Methods compared in the numerical experiments}
        \label{tab:methods_comparison}
        \begin{tabular}{lccc}
            \toprule
            \textbf{Method} & \textbf{Drift} & \textbf{Langevin innovations} & \textbf{ZO directions} \\
            \midrule
            1st-MC & GB & IID & --- \\
            1st-CUD & GB & CUD & --- \\
            0th-MC-MC$(b)$ & ZO & IID & IID \\
            0th-MC-QMC$(b)$ & ZO & IID & RQMC \\
            0th-CUD-MC$(b)$ & ZO & CUD & IID \\
            0th-CUD-QMC$(b)$ & ZO & CUD & RQMC \\
            0th-MC & ZO, $b = 1$ & IID & IID \\
            0th-CUD & ZO, $b = 1$ &  CUD  &  CUD  \\
            \bottomrule
        \end{tabular}
        
        \begin{tablenotes}
            \footnotesize
            \item GB means Gradient-Based, ZO means Zeroth-Order, IID means independent and identically distributed random variables, and RQMC denotes randomized Sobol'.
        \end{tablenotes}
    \end{threeparttable}
\end{table}

The logistic regression experiment compares CUD-driven MC- and QMC-direction variants with $b=1$ and $b=16$. The Lotka-Volterra experiment compares both MC and CUD innovations at $b=16$, together with the single-direction methods. Each experiment uses $R=20$ independent randomizations, with $n_p=2^p-1$ retained iterations for $p=10,\cdots,16$ and $B=512$ burn-in iterations. The theoretical analysis in Section \ref{sec:Theory} applies to independently randomized Gaussian directions; the QMC-direction and joint-CUD variants are included as empirical comparisons.

For a target on $\mathbb R^d$, we consider the coordinatewise test functions
\begin{equation*}
    f_{1,j}(x) = x_j, \quad f_{2,j}(x) = \mathbf{1}\{x_j > 0\}, \quad j = 1, \cdots, d.
\end{equation*}
They measure coordinate means and positive-half-line probabilities, respectively. For method $A$, replication $r$, and retained trajectory length $n_p$, the estimator is
\begin{equation*}
    \widehat{\mu}_{A,p,r,l,j} = \frac{1}{n_p} \sum_{k=1}^{n_p} f_{l,j} \left( X_{B+k}^{(A,p,r)} \right), \quad l \in \{1,2\}.
\end{equation*}
Given numerical reference values $\mu_{\ell,j}^{\mathrm{ref}}$, we report
\begin{equation*}
    \widehat{\mathrm{MSE}}_{A,l}(n_p) = \frac{1}{Rd} \sum_{r=1}^R \sum_{j=1}^d \left( \widehat{\mu}_{A,p,r,l,j} - \mu_{l,j}^{\mathrm{ref}} \right)^2.
\end{equation*}

Each MSE value averages the squared estimation errors over coordinates and independent replications. The resulting errors include sampling fluctuations and approximation bias relative to the numerical reference expectations.

The horizontal axes use a nominal call-budget convention. First-order and single-direction methods are assigned $n_p$ call units, while zeroth-order methods with $b$ directions are assigned $b n_p$ call units. This convention excludes burn-in and counts each symmetric finite-difference pair as one nominal direction evaluation. The actual computational costs are $B+n_p$ gradient evaluations for first-order methods and $2b(B+ n_p)$ potential evaluations for zeroth-order methods. In the Lotka-Volterra experiment, gradient evaluations require sensitivity-augmented ODE solves, whereas potential evaluations require forward ODE solves. Thus, nominal call budgets do not necessarily represent equal computational effort.

Both experiments use numerical reference expectations. Consequently, the reported MSE may be affected by reference uncertainty. Moreover, the selected coordinate and indicator functions do not both satisfy the bounded Lipschitz assumptions of Section \ref{sec:Theory}, so the numerical results are not interpreted as direct verification of the theoretical error bounds.

\subsection{Bayesian Logistic Regression}
We first consider a synthetic Bayesian logistic regression problem with parameter dimension $d=10$ and $N_{\mathrm{data}}=20$ observations. A latent coefficient vector is generated as $\beta^*\sim\mathcal{N}(0,I_d)$. The covariates are independently generated from $x_i\sim \mathcal{N}(0,\Gamma),\ \Gamma_{jk}=2^{-\vert j-k\vert }$, and the binary responses satisfy $y_i \vert x_i, \beta^* \sim \mathrm{Bernoulli} \left( \sigma(x_i^\top \beta^*) \right),\ \sigma(z)=\frac{1}{1+\exp (-z)}$. The realized dataset is held fixed across all sampling methods and randomizations.

Let $X\in\mathbb{R}^{N_\mathrm{data}\times d}$ have rows $x_i^\top$. With the prior $\beta\sim\mathcal{N}(0,I_d)$, the posterior potential, up to an additive constant, is
\begin{equation*}
    U(\beta) = \sum_{i=1}^{N_\mathrm{data}} \left[ \log\left( 1 + \exp(x_i^\top \beta) \right) - y_i x_i^\top \beta \right] + \frac{1}{2} \Vert\beta\Vert^2.
\end{equation*}
Writing 
\begin{equation*}
    D(\beta)=\mathrm{diag}\left(\sigma(x_i^\top\beta)[1-\sigma(x_i^\top\beta)] \right)_{i=1}^{N_\mathrm{data}},
\end{equation*}
we have $\nabla^2 U(\beta)=X^\top D(\beta)X+I_d$. Since $0\leq \sigma(z)[1-\sigma(z)]\leq 1/4$,
\begin{equation*}
    I_d \preceq \nabla^2 U(\beta) \preceq I_d + \frac{1}{4} X^\top X.
\end{equation*}

The potential is therefore strongly convex and has a globally Lipschitz gradient. This example provides a nonlinear target with the convexity and smoothness properties underlying the stability analysis.

Numerical reference values are constructed using RQMC importance sampling with a Gaussian Laplace proposal. Let $\widehat{\beta} = \arg \min_{\beta} U(\beta),\ H=\nabla^2 U(\widehat{\beta}),\ \Sigma_L=H^{-1}.$ The posterior mode is computed using BFGS, and the proposal is $q(\beta)=\mathcal{N}(\widehat{\beta},\Sigma_L)$. Randomized Sobol’ points are transformed to standard Gaussian vectors $z^{(s)}$, giving proposal samples
\begin{equation*}
    \beta^{(s)} = \widehat{\beta} + Lz^{(s)}, \quad LL^\top = \Sigma_L.
\end{equation*}

Writing the unnormalized target density as $\widetilde{\pi}(\beta)=\exp [-U(\beta)]$, the corresponding importance weights satisfy $w_s = \tilde{\pi}\left(\beta^{(s)}\right)/q\left(\beta^{(s)}\right)$. For numerical stability, the normalized weights are evaluated on the logarithmic scale,
\begin{equation*}
    \overline{w}_s = \frac{\exp(\log w_s - \max_t \log w_t)}{\sum_{k=1}^N \exp(\log w_k - \max_t \log w_t)}.
\end{equation*}
The reference quantities are
\begin{equation*}
    \mu_{1,j}^{\mathrm{ref}} = \sum_{s=1}^N \overline{w}_s \, \beta_j^{(s)}\quad
    \mu_{2,j}^{\mathrm{ref}} = \sum_{s=1}^N \overline{w}_s \, \mathbf{1}\{\beta_j^{(s)} > 0\}.
\end{equation*}
The experiment uses $h=0.001,\nu=0.02, B=512$. Numerical reference values are obtained using self-normalized RQMC importance sampling with the Gaussian Laplace proposal described above. The supplied implementation uses $2^{17}=131072$ scrambled Sobol' points to estimate the posterior expectations. Since the stored reference is based on a single randomization, its numerical uncertainty is not independently quantified, and the smallest reported errors should be interpreted with this limitation in mind.

\begin{figure}[h] 
    \centering     
    \includegraphics[width=1\textwidth]{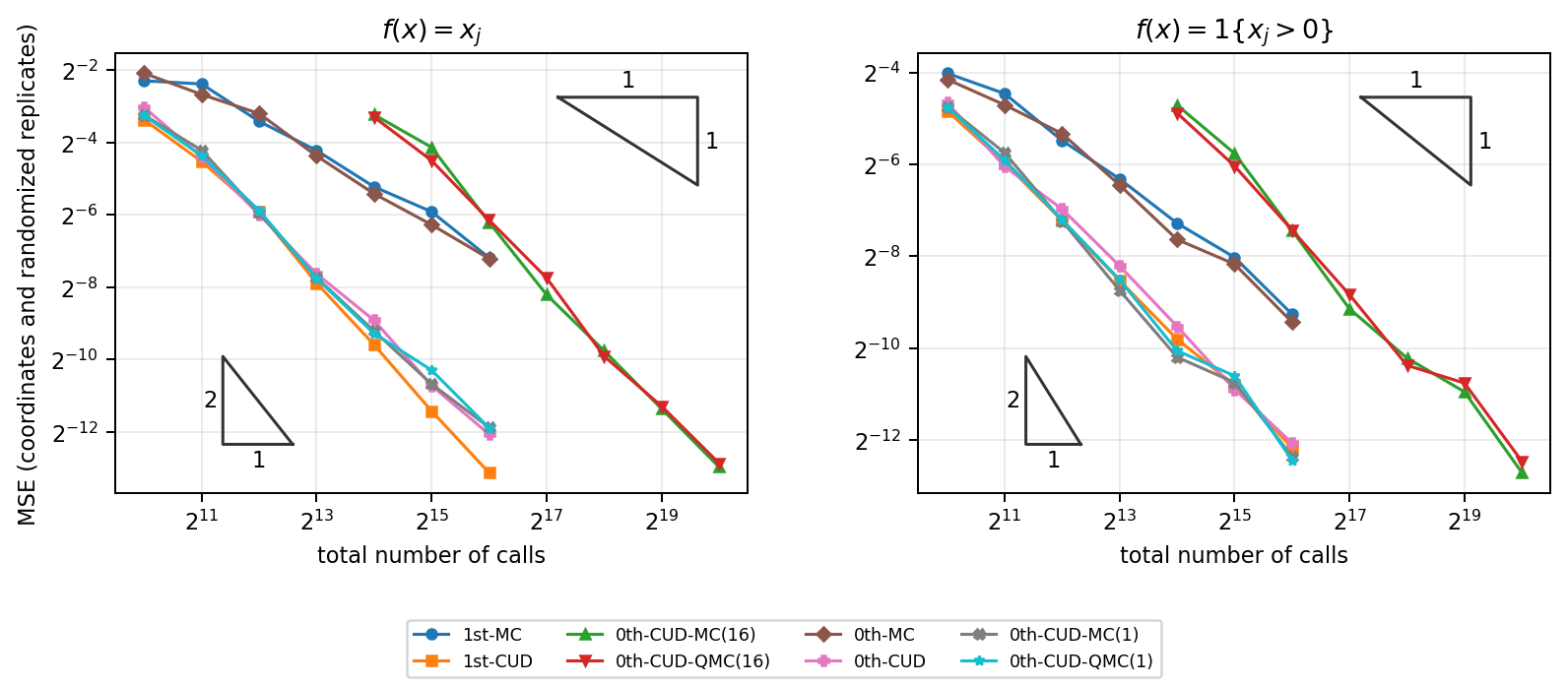}
    \caption{Bayesian logistic regression with $d=10$, $N_{\mathrm{data}}=20$, $h=0.001$, and $\nu=0.02$. Left: estimation of coordinate means, $f_{1,j}(\beta)=\beta_j$. Right: estimation of positive-half-line probabilities, $f_{2,j}(\beta)=\mathbf 1_{\{\beta_j>0\}}$. MSE values are averaged over coordinates and $R=20$ independent randomizations and evaluated relative to the numerical importance-sampling references. Method labels are defined in Table \ref{tab:methods_comparison}. The triangles indicate reference slopes corresponding to $C^{-1}$ and $C^{-2}$, where $C$ denotes the plotted call budget. The CUD innovations are generated using the LFSR-based array-CUD construction. The horizontal axis reports nominal call units, with the $C^{-1}$ and $C^{-2}$ slopes shown as visual references only.}
    \label{fig:logistic}  
\end{figure}

Figure \ref{fig:logistic} shows that replacing independent Langevin innovations with LFSR-based CUD inputs substantially reduces the MSE for both test functions. The single-direction zeroth-order CUD methods retain much of the improvement observed for the first-order CUD benchmark. At $b=1$, MC and randomized Sobol' directions are equivalent in distribution, so their small empirical differences do not indicate an additional QMC advantage. The $b=16$ methods also exhibit decreasing errors but require larger nominal budgets, and randomized Sobol' directions do not consistently outperform independent Gaussian directions. Overall, the main improvement is associated with CUD-driven Langevin innovations.

\subsection{Lotka-Volterra Parameter Inference}
We next consider parameter inference for a Lotka-Volterra model using observed hare–lynx data. Let $x(t)$ and $y(t)$ denote the modeled hare and lynx abundances. Their dynamics satisfy
\begin{equation*}
    \frac{dx(t)}{dt}=\alpha x(t)-\beta x(t)y(t),\quad \frac{dy(t)}{dt}=\delta x(t)y(t)-\gamma y(t),
\end{equation*}
where $\alpha,\beta,\gamma,\delta>0$. Positivity is enforced through the log-parameterization 
\begin{equation*}
    \theta=(\theta_1,\theta_2,\theta_3,\theta_4)^\top=(\log\alpha,\log\beta,\log\gamma,\log\delta)^\top\in\mathbb{R}^4.
\end{equation*}
For a prescribed initial state $z_0$ at time $t_0$, the numerical forward solution is denoted by
\begin{equation*}
    z_\theta(t)=
    \begin{pmatrix}
        x_\theta(t)\\
        y_\theta(t)
    \end{pmatrix},\quad
    z_\theta(t_0)=z_0.
\end{equation*}
The initial state is fixed, so the inference problem concerns the four dynamical parameters.
Let $t_1,\ldots,t_N$ be the observation times and write
\begin{equation*}
    Y_i=
    \begin{pmatrix}
        H_i\\
        L_i
    \end{pmatrix},
    \quad i=1,\cdots,N,
\end{equation*}
Conditional on $\theta$, we assume independent Gaussian observation errors,
\begin{equation*}
    Y_i\vert \theta\sim \mathcal{N}(z_\theta(t_i),\sigma^2I_2),\quad i=1,\cdots,N,
\end{equation*}
with fixed observation-noise scale $\sigma>0$. The likelihood is therefore proportional to
\begin{equation*}
    p(Y\vert \theta)\propto \exp\left[ -\frac{1}{2\sigma^2} \sum_{i=1}^{N} \Vert Y_i - z_\theta(t_i)\Vert^2 \right].
\end{equation*}

We assign a Gaussian prior to the log-parameters, $\theta\sim \mathcal{N}(m_0,\tau^2 I_4)$, where $m_0\in \mathbb{R}^4$ and $\tau>0$ are fixed prior hyperparameters. The posterior density with respect to $\theta$ takes the form $\pi(\theta\vert Y)\propto\exp [-U(\theta)]$, where, up to an additive constant,
\begin{equation*}
    U(\theta) = \frac{1}{2\sigma^2} \sum_{i=1}^{N} \Vert Y_i - z_\theta(t_i)\Vert ^2 + \frac{1}{2\tau^2} \Vert \theta - m_0\Vert ^2.
\end{equation*}

The prior is specified directly on the log-parameters. Accordingly, no additional change-of-variables Jacobian is required in this expression for the density with respect to $\theta$.

We use the annual Hudson's Bay Company hare–lynx records \cite{howard2009modeling} from 1900 to 1920, measured in thousands of pelts. The initial state is fixed at the 1900 observation, $z_0=(30,4)^\top$, and the remaining $20$ annual observations are used in the likelihood. The observation-noise standard deviation is fixed at $\sigma=5$. The Gaussian prior is specified by $$m_0=(\log 0.5,\log 0.025,\log 0.9,\log 0.025)^\top$$ and $\tau=1$, following the parameterization above.

The forward model is solved using LSODA \cite{hindmarsh1983odepack,petzold1983automatic} in log-state coordinates, with relative and absolute tolerances of $10^{-9}$ and $10^{-11}$, respectively, and a maximum internal-step setting of $10^4$. For numerical conditioning, the sampling algorithms operate in Laplace-whitened coordinates centered at a posterior mode, with the transformation determined by the local inverse Hessian. This affine reparameterization preserves the posterior distribution while improving the numerical scaling of the Langevin updates.

We set $h=0.001,\nu=0.02, B=512$, with $b=16$ for the batched zeroth-order methods. First-order gradients are computed using forward sensitivity equations, whereas zeroth-order methods require only potential evaluations. Each potential evaluation involves a forward ODE solve, so a zeroth-order update with $b$ directions requires $2b$ forward solves. First-order updates instead require sensitivity-augmented ODE solves, whose computational cost differs from that of the forward solver.

Numerical reference expectations are obtained by using an independent Metropolis-Hastings computation targeting the same Lotka-Volterra posterior. The independence proposal combines Student-t components centered at selected posterior modes, with eight degrees of freedom and scale factor $1.25$, and a Gaussian prior component with mixture weight $0.02$. Four independent chains are run, each with $1024$ burn-in iterations and $32768$ retained samples, yielding $131072$ retained reference samples.

The reference expectations and trajectory estimates are evaluated in the same Laplace-whitened sampling coordinates, using the two test-function families defined in Section \ref{subsec:Error criteria and computational cost}. Thus, the reported errors measure posterior integration accuracy in the transformed coordinates rather than direct estimation errors for the original log-rates. The positive-half-line probabilities are numerical integration observables and do not measure positivity of the dynamical rates.

Reference quality is assessed using split $\widehat{R}$, effective sample size, and Monte Carlo standard error. The maximum observed $\widehat{R}$ is $1.000142$, and the minimum effective sample size is approximately $56073$. The maximum coordinatewise MCSE is $0.004401$ for posterior means and $0.002426$ for positive-half-line probabilities. The corresponding coordinate-averaged squared MCSE values are approximately $1.65\times 10^{-5}$ and $4.75\times10^{-6}$, respectively. These diagnostics indicate satisfactory numerical precision for the reference computation, although they do not constitute a rigorous bound on reference bias.

\begin{figure}[h] 
    \centering     
    \includegraphics[width=1\textwidth]{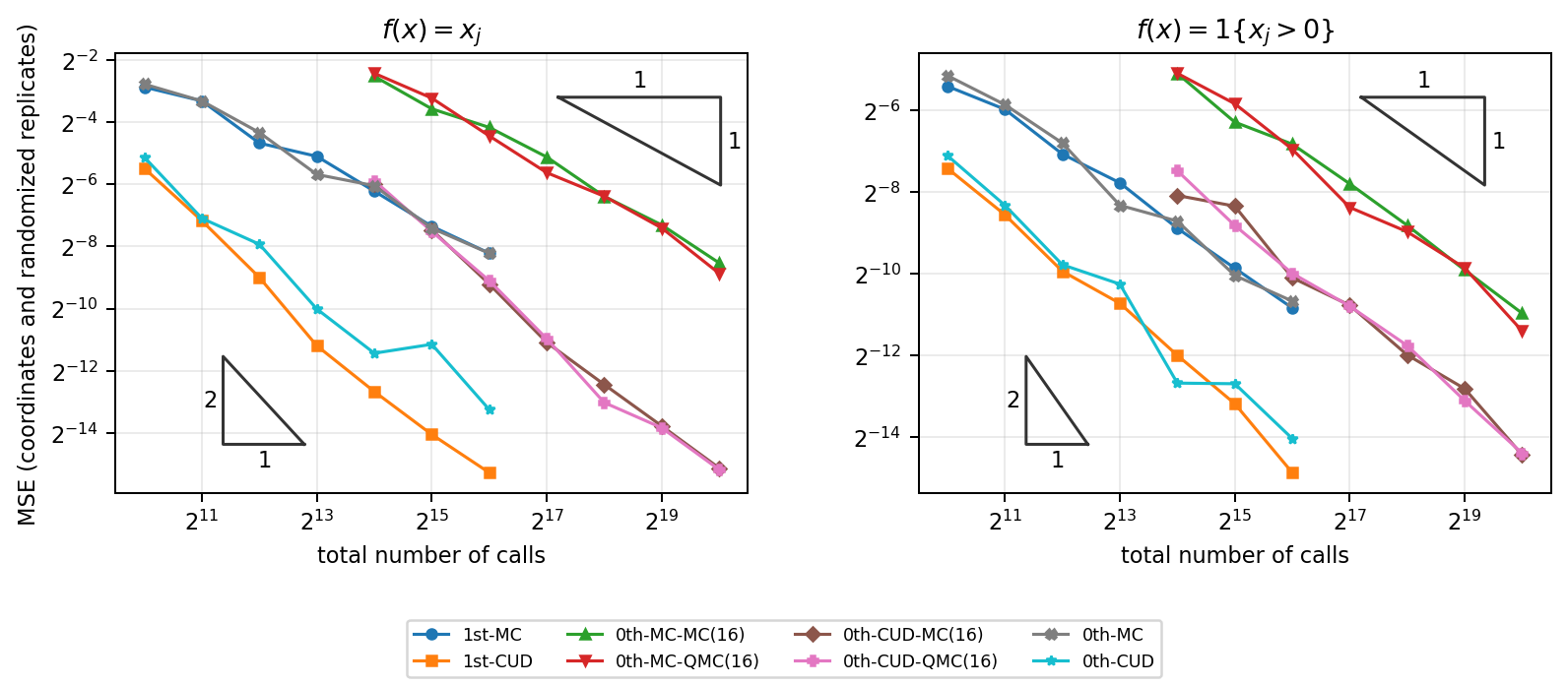}
    \caption{Lotka-Volterra parameter inference from observed hare–lynx data. Left: MSE for coordinate means. Right: MSE for positive-half-line probabilities. Both functionals are evaluated in the Laplace-whitened sampling coordinates. Results are averaged over four coordinates and $R=20$ independent randomizations, relative to the Metropolis-Hastings reference. The experiment uses $h=0.001,\nu=0.02$, and $b=16$ for the batched methods, with LFSR-based CUD innovations. The horizontal axis reports nominal call units, and the slope triangles are visual guides only.}
    \label{fig:lv}  
\end{figure}

Figure \ref{fig:lv} shows that LFSR-based CUD innovations consistently reduce MSE relative to independent Gaussian innovations for both test functions. In the $b=16$ comparisons, 0th-CUD-MC(16) and 0th-CUD-QMC(16) achieve lower errors than their independently driven counterparts throughout the tested trajectory lengths. The single-direction 0th-CUD method also substantially improves upon 0th-MC, indicating that the benefit of structured innovations persists in this ODE-based inverse problem.

The MC- and QMC-direction variants at $b=16$ exhibit similar performance, with neither consistently outperforming the other. Increasing the number of directions also increases the forward-solver cost and does not guarantee better accuracy at a fixed nominal budget. Some of the smallest reported MSE values approach the estimated reference uncertainty, while global strong convexity is not established for this posterior. Accordingly, the slope triangles are interpreted only as visual guides rather than verified convergence rates.

\subsection{Discussion}
The experiments indicate that LFSR-based CUD innovations improve trajectory-based integration accuracy in both the logistic regression and Lotka-Volterra settings. This improvement persists with zeroth-order drift estimation, whereas randomized Sobol' directions do not provide a consistent additional advantage at the tested direction counts. Increasing $b$ introduces a trade-off between gradient-estimation accuracy and computational cost. The joint-CUD method also shows promising numerical performance, although it is not covered by the independent-direction analysis of Section \ref{sec:Theory}. These findings are empirical and remain subject to discretization error, reference uncertainty, and the assumptions underlying the theoretical results.

\section{Conclusion}\label{sec:Conclusion}
This work develops a zeroth-order extension of Langevin quasi-Monte Carlo for settings in which only function evaluations are available. The analysis shows that low discrepancy temporal driving can be combined with randomized finite-difference drifts while retaining contractive stability, but finite direction gradient estimation introduces an additional stochastic contribution that is absent from exact-gradient LQMC. The resulting bounds clarify how this contribution interacts with the discretization, smoothing, and CUD quadrature errors, and identify the number of directions $b$ as an important factor governing how much of the low discrepancy advantage is retained in gradient-free sampling.

Numerical experiments on Bayesian logistic regression and Lotka-Volterra parameter inference indicate that LFSR-based CUD innovations can improve trajectory-based integration accuracy, even with zeroth-order drift estimation. Randomized Sobol' directions do not provide a consistent additional advantage at the tested direction counts, while increasing $b$ introduces a trade-off between gradient-estimation accuracy and computational cost. The theoretical guarantees are restricted to strongly log-concave targets with independently randomized Gaussian directions and do not directly cover the Lotka-Volterra posterior or the exploratory input constructions. Extending the analysis to these settings remains an important direction for future work.

\paragraph*{Acknowledgements}
This work was supported by the National Science Foundation of China (No. 12671500), Guangdong
Basic and Applied Basic Research Foundation (No. 2025A1515011888).

\appendix
\section{Proof of Theorem \ref{theorem:W2 distance}}\label{appendix:proof of W2 distance}
\begin{proof}

    Let $L_t$ solve $d L_t=-\nabla U(L_t)dt+\sqrt{2}d W_t,\ L_0\sim \pi$.     Since $\pi$ is invariant for the Langevin diffusion, $L_t\sim \pi ,\ t\geq 0$. Let $Y_k$ denote the zeroth-order chain generated by $P_{h,\nu,b}$. We couple $Y_k$ and $L_t$ using the same Brownian increments. Thus,
    \begin{align*}
        L_{(k+1)h} &= L_{kh} - \int_{kh}^{(k+1)h} \nabla U(L_s) \, ds + \sqrt{2} \left( W_{(k+1)h} - W_{kh} \right)\\
        Y_{k+1} &= Y_k - h\widehat{g}_{\nu,b}(Y_k; R_{k+1}) + \sqrt{2}(W_{(k+1)h} - W_{kh}).
    \end{align*}

    Define $\Delta_k = L_{kh} - Y_k$ and introduce
    \begin{equation*}
        A_k = \Delta_k - h\{\nabla U(L_{kh}) - \nabla U(Y_k)\},\quad E_k = \int_{kh}^{(k+1)h} \{\nabla U(L_s) - \nabla U(L_{kh})\} ds.
    \end{equation*}
    Choose $Y_0=L_0$ and 
    \begin{equation*}
        \varepsilon_k = \widehat{g}_{\nu,b}(Y_k; R_{k+1}) - \nabla U_\nu(Y_k),\quad b_\nu(Y_k) = \nabla U_\nu(Y_k) - \nabla U(Y_k).
    \end{equation*}
    By \eqref{eq:E_u g_nu}, $\varepsilon_k$ is conditionally centered, whereas $b_\nu(Y_k)$ represents the deterministic bias induced by Gaussian smoothing.
    
    Thus,
    \begin{align*}
        \Delta_{k+1} = \Delta_k &- h \left\{ \nabla U(L_{kh}) - \nabla U(Y_k) \right\} \\
        &- \int_{kh}^{(k+1)h} \left\{ \nabla U(L_s) - \nabla U(L_{kh}) \right\} ds+ h \varepsilon_k + h b_\nu(Y_k).
    \end{align*}

    By \cite[Lemma 2,3,4]{dalalyan2019user}, the synchronous coupling satisfies $\Vert A_k\Vert \leq (1 - m h) \Vert \Delta_k\Vert$, while the stationary Langevin diffusion satisfies $\mathbb{E_\pi}\Vert\nabla U(L)\Vert^2\leq Md$, and the local discretization error is bounded by $\Vert E_k\Vert_{L^2}\leq 1.65Mh^{3/2}\sqrt{d}$, where $\Vert \cdot\Vert_{L^2}:=(\mathbb{E}\Vert \cdot\Vert^2)^{1/2}$.

    We next bound the stochastic gradient error. Conditional on $Y_k$, Lemma \ref{lemma:g_nu second moment} yields
    \begin{align*}
        \mathbb{E}_{R_{k+1}}[\Vert\varepsilon_k\Vert^2\vert Y_k]&=\mathbb{E}_{R_{k+1}}[\Vert\widehat{g}_{\nu,b}(Y_k; R_{k+1}) - \nabla U_\nu(Y_k) \Vert^2\vert Y_k]\\
        &\leq \frac{2(d+2)}{b}\Vert\nabla U(Y_k)\Vert^2+\frac{M^2\nu^2}{2b}d(d+2)(d+4).
    \end{align*}
    Furthermore,
    \begin{equation*}
        \mathbb{E}[\Vert\varepsilon_k\Vert^2]=\mathbb{E}[\mathbb{E}[\Vert\varepsilon_k\Vert^2\vert Y_k]]\leq \frac{2(d+2)}{b}\mathbb{E}\Vert\nabla U(Y_k)\Vert^2+\frac{M^2\nu^2}{2b}d(d+2)(d+4).
    \end{equation*}
    For $\Vert\nabla U(Y_k)\Vert^2$, we have $\Vert\nabla U(Y_k)\Vert^2 \leq 2\Vert\nabla U(Y_k) - \nabla U(L_{kh})\Vert^2 + 2\Vert\nabla U(L_{kh})\Vert^2$. Taking expectations and applying Assumption \ref{assumption:potential function} together with \cite{dalalyan2019user} yields
    \begin{align*}
        \mathbb{E}\Vert\nabla U(Y_k)\Vert^2 &\leq 2\mathbb{E}\Vert\nabla U(Y_k) - \nabla U(L_{kh})\Vert^2 + 2\mathbb{E}\Vert\nabla U(L_{kh})\Vert^2\\
        &\leq 2M^2\mathbb{E}\Vert\Delta_k\Vert^2+2Md.
    \end{align*}
    Define $r_k=\Vert\Delta_k\Vert_{L^2}=(\mathbb{E}\Vert\Delta_k\Vert^2)^{1/2}$, we have $\mathbb{E}[\Vert\varepsilon_k\Vert^2]\leq 4\frac{d+2}{b}M^2r_k^2+V_b^2$.
    
    Let $\mathcal{F}_k$ denote the information available before the new randomization $R_{k+1}$ is generated. Then $A_k$ is $\mathcal{F}_k$-measurable, while the unbiasedness of the zeroth-order estimator implies $\mathbb{E}_{R_{k+1}}[\varepsilon_k\vert \mathcal{F}_k]=0$. Hence
    \begin{equation*}
        \mathbb{E}\langle A_k,\varepsilon_k\rangle=\mathbb{E}\left[\mathbb{E}_{R_{k+1}}(\langle A_k,\varepsilon_k\rangle\vert \mathcal{F}_k)\right]=\mathbb{E}\left[\langle A_k,\mathbb{E}_{R_{k+1}}(\varepsilon_k\vert \mathcal{F}_k)\rangle\right]=0.
    \end{equation*}
    Thus
    \begin{align*} 
        \Vert A_k+h\varepsilon_k\Vert_{L^2}^2 
        &= \mathbb E\Vert A_k\Vert^2 +2h\mathbb E\langle A_k,\varepsilon_k\rangle +h^2\mathbb E\Vert\varepsilon_k\Vert^2\\ 
        &\leq (1-mh)^2\mathbb{E}\Vert\Delta_k\Vert^2+0+h^2\left(4\frac{d+2}{b}M^2\mathbb{E}\Vert\Delta_k\Vert^2+V_b^2\right)\\
        &=\left[(1-mh)^2+4\frac{d+2}{b}M^2h^2 \right]r_k^2+h^2V_b^2.
    \end{align*}

    The step-size condition implies $(1-mh)^2+4\frac{d+2}{b}M^2h^2 \leq \left(1-\frac{mh}{2}\right)^2$. Let $\rho:=1-\frac{mh}{2}$, $\phi(x):=\sqrt{\rho^2 x^2+h^2V_b^2}$, $C:=1.65Mh^{3/2}\sqrt{d}+h\beta_\nu$. Then $r_{k+1}\leq \phi(r_k)+C$. Since $h\leq 2/(M+m)$, we have $mh\leq 1$, and therefore $\rho\in (0,1)$. Define $A=\sqrt{2h/m}V_b$, we obtain
    \begin{equation*}
        A^2 - \phi(A)^2 = (1 - \rho^2)A^2 - h^2 V_b^2 = h^2 V_b^2 \left( 1 - \frac{mh}{2} \right) \geq 0,
    \end{equation*}
    so that $\phi(A)\leq A$. Moreover,
    \begin{equation*}
        \phi'(x) = \frac{\rho^2 x}{\sqrt{\rho^2 x^2 + h^2 V_b^2}} \le \rho, \qquad x \geq 0, 
    \end{equation*}
    and hence $\phi$ is $\rho$-Lipschitz on $[0,\infty)$. 

    Let $s_k=(r_k-A)_+$. If $r_k\leq A$, then $\phi(r_k)\leq \phi(A)\leq A$. If $r_k\geq A$, then $\phi(r_k) - A \le \phi(r_k) - \phi(A) \leq \rho(r_k - A)$. Consequently, $ s_{k+1} \leq \rho s_k + C$. Since $s_0\leq r_0$, 
    \begin{equation*}
        s_k \leq \rho^k r_0 + \frac{C}{1 - \rho} = \rho^k r_0 + \frac{2C}{mh}. 
    \end{equation*}
    Therefore, 
    \begin{equation*}
        r_k \leq \sqrt{\frac{2h}{m}} V_b + \left( 1 - \frac{mh}{2} \right)^k r_0 + \frac{2C}{mh}. 
    \end{equation*}
    Taking $r_0=0$ yields
    \begin{equation*}
        r_k \le \frac{3.3M}{m} \sqrt{hd} + \frac{2\beta_\nu}{m} + \sqrt{\frac{2h}{m}} V_b = B_{h,\nu,b}.
    \end{equation*}
    
    Substituting $r_0=0$, there is $W_2\left(\pi P_{h,\nu,b}^k,\pi\right)\leq \Vert Y_k-L_{kh}\Vert_{L_2}=r_k\leq B_{h,\nu,b}$.
\end{proof}

\bibliographystyle{elsarticle-num}
\bibliography{references}

\end{document}